# Living Mechanical Metamaterials Access an Inverse-Ashby Regime, Self-heal, and Power Wireless Sensing

**Wenxuan Meng[1], Wenyun Lu[1], Jianzhe Luo[1], Kaveh Barri[2], Yeheng Min[3], Pengcheng Jiao[3], Amir H. Alavi[1,4,a]**

## Abstract

**Engineered living materials can grow, respond, and repair, yet their mechanical properties are often variable and difficult to program with structural precision. Mechanical metamaterials address this limitation through geometry, providing deterministic load paths and programmable deformation modes. However, they typically remain static after fabrication and cannot autonomously adapt, heal, or evolve. Here, we bridge these complementary limitations by introducing engineered living mechanical metamaterials that integrate architected lattices with a living fungal phase, allowing structure to organize mechanical function while biology introduces a dynamic temporal dimension. A key finding of this platform is an inverse-Ashby adaptive regime, in which the effective stiffness increases while the effective density simultaneously decreases during biological colonization. Across two lattice architectures, the effective modulus increased from 1.669 to 1.798 MPa and from 0.712 to 0.821 MPa over 30 days, while the effective density decreased by 13.4% and 16.3%, respectively. We quantify this unprecedented coupled stiffness-density evolution using an inverse-Ashby adaptation coefficient. Heat-killed controls showed only minor mechanical and density changes, supporting a contribution from active biological processes. Moreover, the living lattices autonomously recovered stiffness after controlled local and ligament-scale damage through targeted fungal regrowth. A temporal healing adaptation coefficient was introduced to quantify the rate of mechanically recovered function. Environmental dormancy successfully paused stiffness evolution for 30 days, whereas rehydration and nutrient supply restored biological activity and renewed stiffening. Advancing beyond passive multifunctionality, we demonstrate that the living fungal phase enables the material to operate as an active sensing and triboelectric energy harvesting medium. We redesigned one of the living architected lattices to directly convert mechanical deformation into electrical signals, allowing the structure itself to function as a self-powered sensor. Under cyclic loading, voltage, current, and power evolved concurrently with biological growth, damage, and recovery, directly linking the physical mechanical state to a real-time electrical response. The voltage output increased from approximately 10 to 428 mV during growth, reached a maximum power of 4.26 nW, and allowed the living metamaterial to transmit its mechanical state wirelessly over distances up to 10 cm. These results establish a proof-of-concept living metamaterial platform that combines growth-dependent mechanical adaptation, self-healing, dormancy-reactivation, energy harvesting, sensing, and wireless signal transmission.**

## Introduction

Living systems provide a compelling model for embedding intelligence directly into matter. Rather than relying on separate sensors, controllers, and repair mechanisms, biological materials continuously interact with their surroundings, alter their internal organization, preserve function under changing conditions, and recover after damage [1-3]. Cells and cellular networks sense local conditions, consume available resources, construct and remodel structural components, and coordinate responses across multiple length scales [4,5]. These capabilities have motivated the development of engineered living materials, in which viable organisms are incorporated into synthetic or biological matrices to create materials that can grow, respond, self-maintain, or change function over time [6-8]. Most engineered living materials have followed two broad routes. One approach uses microorganisms, particularly bacteria, to produce extracellular matrices, mineral phases, or functional molecules (e.g. [9-11]). Another incorporates living materials into scaffolds that provide shape support, or to enhance selected mechanical or thermal properties (e.g. [12-14]). However, these systems do not integrate a living phase with deliberately programmed deformation modes to produce time-evolving stiffness, damage-triggered recovery, dormancy–reactivation, energy harvesting, self-sensing, and remote signal readout within the same structure. Thus, while prior architected living materials demonstrate that geometry can support biological function, they do not yet exhibit the broader combination of adaptive and information-bearing behaviors required for material-level intelligence.

[1]*Department of Civil and Environmental Engineering, University of Pittsburgh, Pittsburgh, PA, USA*
[2]*Department of Civil and Systems Engineering, Johns Hopkins University, Baltimore, MD, USA*
[3]*State Key Laboratory of Ocean Sensing & Ocean College, Zhejiang University, Zhoushan, China*
[4]*Department of Mechanical Engineering and Materials Science, University of Pittsburgh, Pittsburgh, PA, USA*
[a]Email: alavi@pitt.edu (A.H. Alavi)

Mechanical metamaterials offer a complementary route toward materials with more deeply embedded intelligence [15,16]. Their behavior is governed not only by composition, but also by the geometry and arrangement of their internal architecture [17]. Through this architecture, deformation, stiffness, instability, contact, energy absorption, and signal transmission can be deliberately programmed [18]. Mechanical metamaterials can therefore serve as physical carriers that organize how forces, deformations, and information move through a material. Yet most existing metamaterials remain fixed after fabrication. Their architecture may be highly programmable at the design stage; however, they generally lack an internal mechanism for continued growth, recovery, or autonomous modification during service. The integration of a living phase with a mechanical metamaterial provides a route to overcome this limitation. In such a system, the architecture can define the mechanical framework and constrains where deformation, contact, and load transfer occur, while the living phase modifies these pathways over time. Biological growth can reinforce compliant regions, bridge discontinuities, alter interfaces, and restore connectivity after damage [19]. In this sense, the metamaterial provides the engineered body of the system, whereas the living phase introduces the capacity for continued change after fabrication. The resulting intelligence is not cognitive; rather, it refers to a material-level capacity to sense mechanical states, adapt properties, retain functional changes, recover from damage, and transmit information through the material itself. Fungal mycelium is particularly well suited to this role. Mycelium develops as a distributed fibrous network capable of penetrating pores, adhering to surfaces, bridging gaps, and forming mechanically connected pathways [20,21]. Its chitin- and glucan-rich cell walls support interfacial adhesion and structural reinforcement, while continued hyphal growth can restore connectivity after local damage [22]. The electrical behavior of hydrated mycelium is mediated by ionic transport and is influenced by hydration, network continuity, and electrode–material interfaces, supporting its use as an active component in electromechanical systems [23,24]. These combined mechanical, biological, and electrical characteristics allow the fungal phase to contribute simultaneously to structural evolution, repair, charge collection, and signal transmission. Nature also provides structural precedents for coupling fungal growth with efficient architecture. Fungal fruiting bodies often exhibit porous, lamellar, or branching architectures that provide large functional surface areas with relatively low biomass investment [25,26]. Such structures suggest that open architectures can simultaneously provide mechanical support, transport pathways, growth space, and environmental access. Translating these principles into engineered lattices creates an opportunity to control not only where the fungus grows, but also how that growth contributes to load sharing and functional response.

Here, we introduce engineered living mechanical metamaterials (ELMMs), in which an architected lattice serves as the programmable structural framework and a living fungal network functions as an evolving mechanical and electromechanical phase. The lattice geometry defines the load paths, deformation modes, growth channels, triboelectric interfaces, and signal-collection pathways, while the fungal phase introduces growth-dependent adaptation, damage recovery, dormancy and reactivation, and time-dependent electrical functionality. This integration creates a material system whose behavior is not fixed at fabrication and instead continues to evolve through interactions among architecture, biology, mechanical loading, and the environment. Across two distinct lattice architectures, we show that fungal colonization produces an inverse-Ashby adaptive stiffening response, with effective modulus increasing as effective density decreases. We further demonstrate biologically driven recovery after local and ligament-scale damage, reversible dormancy and reactivation, and growth-dependent electromechanical behavior. By redesigning one architecture to incorporate triboelectric interfaces and fungal electrical pathways, we enable the living metamaterial to harvest mechanical energy, self-sense deformation, and transmit information about its mechanical state wirelessly. These results establish ELMMs as a class of architected living systems in which programmable geometry directs biological growth into adaptive mechanical, self-healing, energy-harvesting, and remotely readable functions.

# Results

## Design strategy

We present ELMMs that integrate architected lattices with a viable fungal phase. The design was motivated by the broader objective of embedding intelligence-like behavior directly within matter rather than introducing it through externally attached sensors, controllers, or repair systems. As illustrated in Fig. 1a, the mechanical metamaterial architecture provides the programmable physical framework by defining load paths, deformation modes, growth channels, contact interfaces, and signal-collection pathways. The living fungal phase introduces a *temporal dimension* through growth, dormancy, reactivation, and regrowth, allowing the properties of the material to continue evolving after fabrication. Neither component alone provides the complete response: the polymer lattice offers geometric programmability but remains temporally fixed, whereas the fungal network can grow and reorganize but requires architectural guidance to direct that activity toward mechanically and electrically active regions.

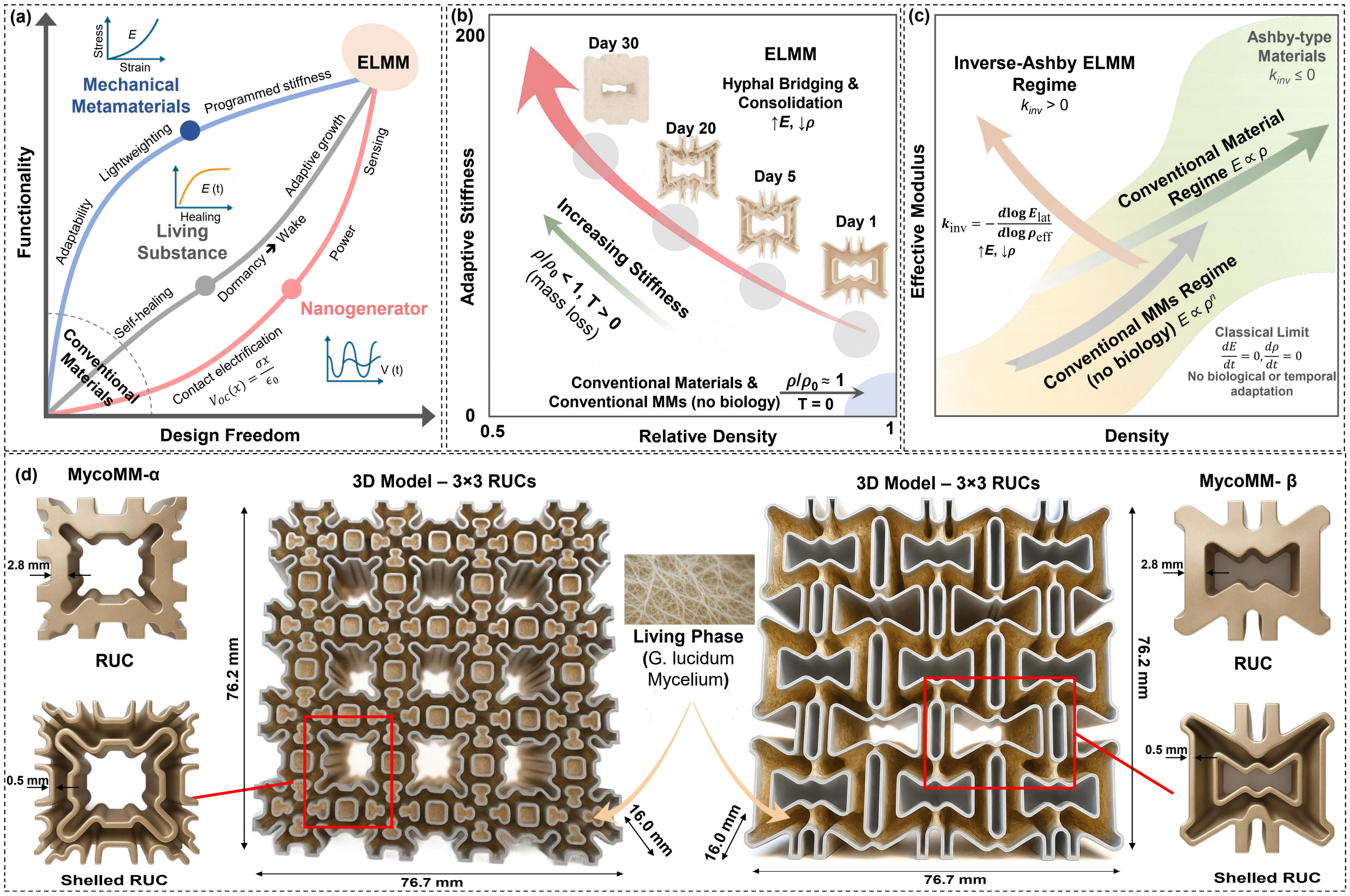

**Fig. 1 | Concept and design framework for ELMMs. (a)** Qualitative conceptual map illustrating complementary capabilities of passive structural materials, mechanical metamaterials, living materials, nanogenerators, and ELMMs. The positions are schematic and are not intended as quantitative rankings of design freedom or functionality. The metamaterial architecture provides programmable mechanical and electromechanical behavior, while the living fungal phase introduces growth, adaptation, healing, and temporal evolution. **(b)** Schematic evolution of adaptive stiffness and relative density during fungal colonization. Similar time-dependent stiffening can occur in other evolving or crosslinking materials; the distinguishing feature examined here is the simultaneous decrease in effective density. As the living phase grows, hyphal bridging, interfacial bonding, and network consolidation increase stiffness, while biological substrate conversion and mass loss reduce effective density. **(c)** Comparison between conventional Ashby-type behavior, in which stiffness generally increases with density, and the proposed inverse-Ashby ELMM regime, in which stiffness increases while density decreases over time. **(d)** (d) Representative unit cells (RUCs), corresponding shelled RUCs containing the integrated fungal-growth grooves, and 3 × 3 lattice specimens for MycoMM-α and MycoMM-β. All lattice specimens measured approximately 76.2 mm × 76.7 mm × 16.0 mm.

We hypothesized that embedding a living fungal network within an architected lattice could create a single material platform capable of: (i) growth-mediated stiffness adaptation, (ii) autonomous mechanical recovery through hyphal regrowth, (iii) dormancy and subsequent reactivation, (iv) harvesting energy from cyclic deformation, (v) intrinsic sensing of force and damage, and (vi) self-powered wireless transmission of the resulting electromechanical signal. In this framework, *functionality* describes the range of behaviors performed by the material, whereas *design freedom* describes the extent to which these behaviors can be programmed through architecture, composition, and biological organization. Conventional materials generally provide limited post-fabrication evolution because their properties are governed largely by fixed composition. Engineered living materials introduce growth and repair, although their mechanical response is often not controlled through a deliberately programmed internal architecture. MMs provide this architectural control, yet they are typically nonliving and cannot independently grow, heal, or update their properties during service. ELMMs combine these complementary attributes by using architecture to organize biological activity and translate it into mechanical and electromechanical function.

The main hypothesis of this work is that biological colonization can produce an unconventional stiffness–density evolution. Figure 1b illustrates the proposed trajectory over time, while Fig. 1c compares this behavior with the conventional Ashby regime for passive cellular materials. In this regime, elastic modulus generally increases with density according to a power-law relationship, with the exponent commonly ranging from approximately 1 to 2 [1]. For a fixed external volume, stiffness and mass therefore typically increase together. We hypothesize that fungal colonization enables an ELMM to access an *inverse-Ashby regime* through the coupled effects of biological mass conversion and structural reinforcement. As hyphae propagate through the groove network and lattice apertures, they adhere to the lattice walls, bridge gaps, connect neighboring regions, and reinforce mechanically active load paths, thereby reducing local compliance and increasing the effective modulus of the full lattice. Simultaneously, fungal metabolism consumes the nutrient supplement and lignocellulosic substrate. During aerobic respiration, carbon-containing compounds are converted into carbon dioxide and water that can leave the material system, while moisture exchange and the release of volatile metabolic products may further reduce the measured mass. Consequently, the ELMM can become lighter even as its internal connectivity and mechanically active load paths are strengthened. The present measurements quantify effective density rather than pore volume or internal porosity directly. Accordingly, the observed density decrease is attributed to net mass loss within a fixed external volume, while the relative contributions of substrate metabolism, water exchange, and internal pore evolution were not independently resolved. We define this coupled increase in effective stiffness and decrease in effective density as *inverse-Ashby adaptive stiffening* and quantify it using the *inverse-Ashby adaptation coefficient*:

$$k_{\text{inv}} = -\frac{d\log E}{d\log \rho} \tag{1}$$

where $E$ is the effective compressive lattice modulus and $\rho$ is the effective density of the complete living material system. A positive value, $k_{\text{inv}} > 0$, denotes an upward-and-leftward trajectory in $E$–$\rho$ space, corresponding to simultaneous stiffening and density reduction. Conventional passive materials and static MMs generally exhibit $k_{\text{inv}} \leq 0$ because a decrease in density is normally accompanied by reduced stiffness. In the proposed ELMM, $k_{\text{inv}} > 0$ reflects the coupling of metabolic mass loss with growth-mediated reinforcement, establishing a time-dependent mechanical regime governed jointly by architecture, biology, and environmental exchange. The same living network also provides a pathway for autonomous recovery after damage. When a local defect interrupts a load path, viable hyphae can extend across the damaged region, reconnect separated fungal domains, rebuild interfacial contact, and partially restore mechanical continuity. The lattice architecture constrains this regrowth toward mechanically relevant regions rather than allowing it to occur randomly throughout an unconstrained biological mass. To quantify the rate and magnitude of stiffness recovery, we define the *temporal healing adaptation coefficient*:

$$k_{\text{heal}}^{T} = \frac{T}{\Delta t/t_0}, T = \frac{\Delta E}{E_0} \tag{2}$$

where $E_0$ is the effective modulus immediately after damage, $\Delta E$ is the subsequent increase in modulus during healing, $\Delta t$ is the recovery interval, and $t_0$ is a reference time. A positive $k_{\text{heal}}^{T}$ indicates biologically driven stiffness recovery, with larger values corresponding to greater recovery over a shorter period. Unlike the inverse-Ashby response, which describes the coupled evolution of stiffness and density during colonization, $k_{\text{heal}}^{T}$ specifically describes the restoration of mechanical performance after damage. We further explore advanced functionality by designing the ELMM architecture to convert mechanical deformation into electrical output. Dual-material contact interfaces within the lattice generate repeated contact, separation, and localized sliding during cyclic loading, thereby producing triboelectric charge. The hydrated fungal network serves as a living ionic and interfacial pathway for charge collection and transmission. Through this design, the ELMM realizes both energy harvesting and self-sensing functions. Variations in applied force alter contact pressure, real contact area, and local separation distance, whereas structural damage modifies the deformation and contact kinematics of affected unit cells; both effects are reflected in the measured voltage response. We also explore remote detection of the deformation-induced signal to enable self-powered wireless readout without a conventional powered sensor node. Taken together, Figs. 1a–c establish the design logic of the ELMM platform. The architecture defines where deformation, growth, contact, and signal generation occur, while the living phase enables these pathways to evolve through colonization, dormancy, reactivation, and healing. Their coupling enables adaptive mechanics, inverse-Ashby stiffening, damage recovery, energy harvesting, sensing, and wireless signal transmission within a single material system.

To evaluate the proposed ELMM framework, we conducted controlled experiments using a viable fungal phase integrated within architected polymer lattices. The basidiomycete *Ganoderma lucidum* was selected because its hyphal network can form mechanically connected fibrous pathways, produce a polysaccharide-rich extracellular matrix, and establish adhesive interfaces with polymer surfaces. Its ability to maintain growth under ambient laboratory conditions also makes it suitable for repeated mechanical loading, dormancy–reactivation, and self-healing experiments. The framework was first evaluated using two planar MM architectures, denoted MycoMM-α and MycoMM-β. MycoMM-α served as the baseline structural design, whereas MycoMM-β provided an alternative topology for examining the influence of architecture on fungal integration and mechanical adaptation. Both designs were selected from a larger pool generated using our in-house generative design algorithm [28]. Their plate–aperture geometries were compatible with integrated grooves for inoculum placement, hydration, and nutrient delivery while preserving open cellular regions for deformation and fungal bridging. Figure 1d presents the representative unit cells (RUCs) and corresponding 3 × 3 lattice specimens for MycoMM-α and MycoMM-β. Here, the RUC denotes the underlying geometric unit cell, whereas the shelled RUC denotes the fabricated unit cell including the surrounding polymer walls and integrated groove network used to contain and guide the fungal phase. All lattices were fabricated from thermoplastic polyurethane (TPU) using fused deposition modeling. TPU was selected because it remained compatible with the fungal incubation conditions and provided a sufficiently compliant structural framework for resolving growth-induced changes in effective stiffness under low-frequency loading. Each specimen measured approximately 76.2 mm × 76.7 mm × 16.0 mm and contained nine RUCs arranged in a 3 × 3 array. Shallow surface grooves were incorporated into the lattice walls to accommodate the living phase, with perimeter ports used for inoculation and subsequent hydration. A dehydrated mycelium composite consisting of fungal mycelium precolonized on a lignocellulosic hemp-hurd substrate was used as the living phase. The dehydrated composite was reactivated under aseptic conditions by adding sterile water and the flour-based nutrient supplement supplied with the growth kit. Following hydration and thorough mixing, the material formed a moldable inoculum that was distributed along the groove network and gently compacted to promote continuous contact with the lattice walls. The reactivated inoculum was transferred into the integrated grooves using sterile tweezers and gently compacted to establish continuous contact with the TPU walls while preserving the open apertures of the unit cells.

After inoculation, hydration and nutrient availability were maintained to support hyphal colonization, interfacial consolidation, and growth-mediated evolution of the lattice properties. To reduce environmental variability, all specimens were maintained in a mushroom growth chamber equipped with automatic temperature control and humidification (Fig. S1, Supplementary Materials). Incubation was conducted at 23 °C and 70% relative humidity for 30 days. Specimens were removed only at scheduled imaging and mechanical or electrical testing intervals and were returned to the chamber immediately afterward. To standardize hydration, each specimen was misted daily with 1 mL of sterile water. Fungal development was tracked through optical microscopy and specimen-scale imaging. Figures 2 and 3 show the filled groove networks, perimeter ports, and progressive colonization of MycoMM-α and MycoMM-β, respectively. In both designs, hyphae extend along the TPU walls, bridge adjacent apertures, and consolidate into increasingly continuous networks. Higher-magnification imaging further revealed fungal adhesion to the polymer surface, accumulation of extracellular material at interfacial contacts, and progressive closure of local microgaps.

## Growth-driven inverse-Ashby adaptation

Mechanical testing was performed to quantify the evolution of $E$ during 30 days of fungal colonization in MycoMM-α and MycoMM-β. Specimens were evaluated under quasi-static compression and low-frequency cyclic loading at 0.5 Hz. The effective modulus was obtained from the loading branch of the stress–strain response using a procedure adapted from ISO 13314:2011 for porous and cellular materials [29]. We refer to this quantity as the effective compressive modulus because it is calculated from the nominal stress-strain response of the complete lattice envelope and therefore represents the homogenized response of the polymer architecture, fungal-composite phase, interfaces, pores, and evolving connectivity rather than the intrinsic Young's modulus of any constituent. A 5 mm displacement-controlled loading amplitude was applied at each growth stage to maintain the same nominal deformation level. Specimen dimensions were measured before each test to account for small changes caused by incubation and previous loading. The complete force–displacement responses for all growth days and both lattice designs are provided in the Supplementary Materials. Videos S1 and S2 show the compression tests for MycoMM-α and MycoMM-β, respectively. Before fungal integration, the uncolonized MycoMM-α and MycoMM-β lattices exhibited effective compressive moduli of 1.548 and 0.619 MPa, respectively (Fig. S1, Supplementary Materials). The uncolonized controls were maintained for 30 days under the same incubation and hydration conditions as the living lattices and were subsequently retested using the same procedure. Their effective moduli remained within 0.5% of their initial values, indicating negligible time-dependent evolution of the printed frameworks in the absence of the living fungal phase.

MycoMM-α exhibited a progressive sequence of fungal integration and mechanical stiffening over the 30-day period, as shown in Figs. 2a–o. Fungal growth remained spatially heterogeneous, as expected for a living filamentous network. Optical imaging was therefore used to monitor regional colonization and bridging rather than to assume spatially uniform fungal distribution. Figure 2p compares the undeformed configuration ($\varepsilon = 0\%$) with the compressed state under a 5 mm displacement, corresponding to a nominal compressive strain of 6.6%. On Day 1, the fungal phase remained primarily localized within the inoculated groove network, with an apparent areal coverage of approximately 12–15% and limited bridging across nearby apertures (Figs. 2a). The corresponding stress–strain response yielded $E = 1.669$ MPa, while the effective density was 0.374 g $cm^{-3}$ (Fig. 2k). By Day 5, early bridging was visible across adjacent wall edges, the coverage increased to approximately 25–30%, and $E$ increased to 1.745 MPa as the density decreased to 0.363 g $cm^{-3}$ (Figs. 2b,l). Continued network consolidation on Day 10 increased the coverage to approximately 40–45%, with $E = 1.767$ MPa and $\rho = 0.352$ g $cm^{-3}$ (Figs. 2c,m). By Day 20, pronounced hyphal thickening and interfacial consolidation were evident, corresponding to approximately 55–60% coverage, with $E = 1.785$ MPa and $\rho = 0.331$ g $cm^{-3}$ (Figs. 2d,n). Mature colonization was observed on Day 30, with approximately 70–75% coverage, partial filling of the apertures, and continuous fungal pathways throughout the lattice (Fig. 2e). At this stage, $E$ reached 1.798 MPa and the density decreased to 0.324 g $cm^{-3}$ (Fig. 2o).

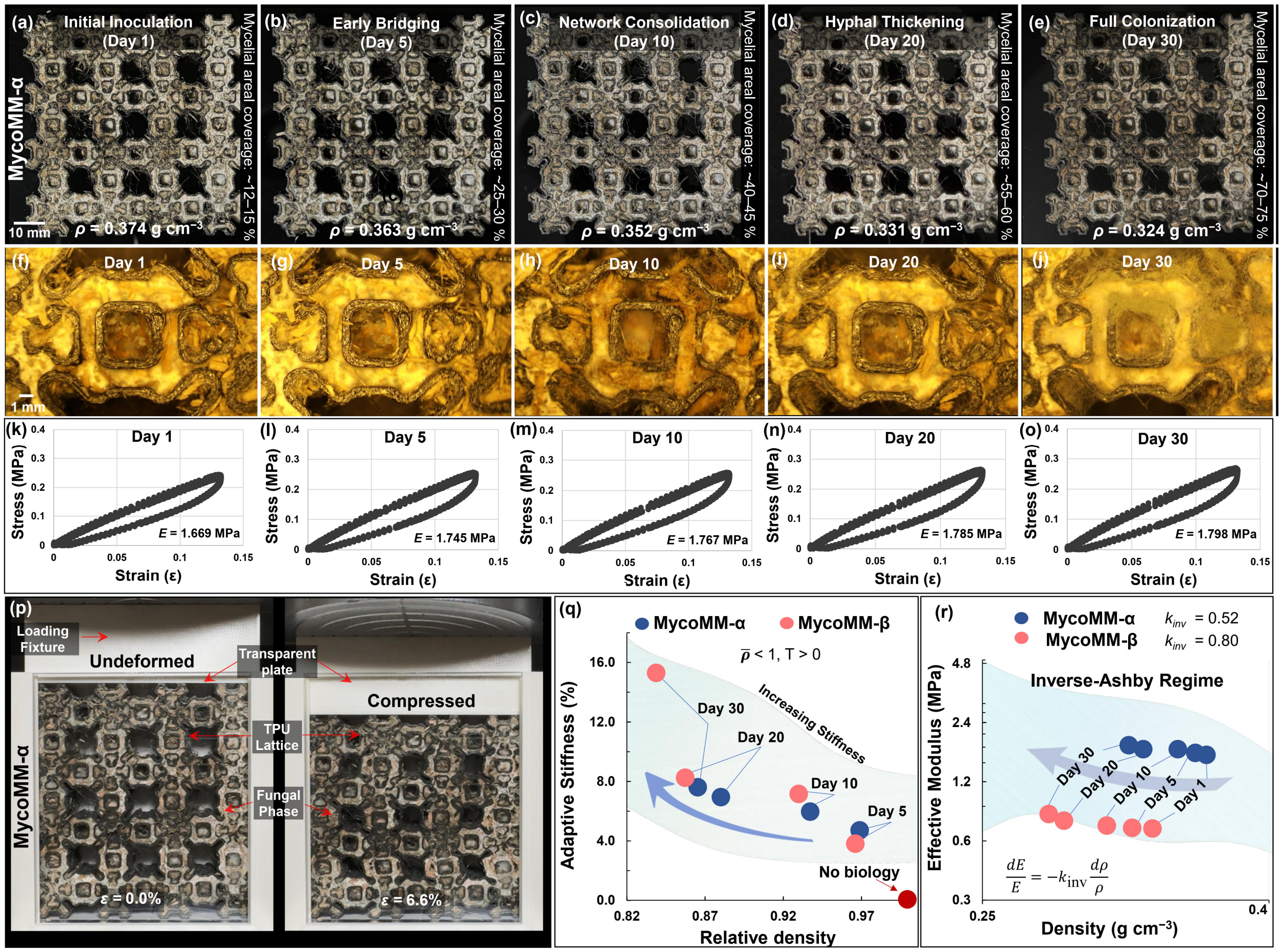

**Fig. 2 | Growth-mediated stiffening and inverse-Ashby evolution of MycoMM-α. (a–e)** Macroscopic images of MycoMM-α after 1, 5, 10, 20, and 30 days of fungal growth, showing the progression from initial inoculation to early bridging, network consolidation, hyphal thickening, and full colonization. The estimated mycelial surface coverage increased from approximately 12.5% to 70–75%, while the effective density decreased from 0.374 to 0.324 g $cm^{-3}$. Scale bar, 10 mm. **(f–j)** Representative microscopic images showing progressive fungal growth, bridging, and consolidation within the lattice features over the same period. Scale bar, 1 mm. **(k–o)** Representative cyclic compressive stress–strain responses measured on Days 1, 5, 10, 20, and 30. The effective modulus increased from

1.669 MPa on Day 1 to 1.798 MPa on Day 30. **(p)** Representative MycoMM-α specimen in the undeformed state, $\varepsilon = 0\%$, and under 5 mm of compression, corresponding to a nominal compressive strain of $\varepsilon = 6.6\%$. A transparent plate was used to distribute the applied displacement across the specimen. **(q)** Adaptive stiffness as a function of relative density for MycoMM-α and MycoMM-β, normalized to their respective Day 1 states. Both living architectures transitioned toward higher stiffness and lower relative density, whereas the uncolonized control remained near the no-adaptation state. **(r)** Effective modulus–density trajectories of MycoMM-α and MycoMM-β within the inverse-Ashby regime. The corresponding inverse-Ashby coefficients were $k_{\mathrm{inv}} = 0.52$ and and $k_{\mathrm{inv}} = 0.80$, respectively, as defined by $dE/E = -k_{\mathrm{inv}}\, d\rho/\rho$.

Relative to Day 1, these endpoint values correspond to a 7.7% increase in modulus and a 13.4% reduction in effective density. The structural stiffness, $k$, of MycoMM-α followed the same overall evolution. The measured values were 60.65, 64.03, 63.98, 65.69, and 66.81 N $mm^{-1}$ on Days 1, 5, 10, 20, and 30, respectively (Fig. S2, Supplementary Materials). Although a small decrease occurred between Days 5 and 10, the overall 30-day response showed a net increase of 10.2%. This minor nonmonotonicity is consistent with the evolving biological interface, where fungal growth, hydration redistribution, local compaction, and contact formation do not necessarily progress at identical rates. Nevertheless, the modulus, stiffness, imaging, and density results collectively show a clear long-term stiffening trend.

MycoMM-β exhibited the same biological sequence but a stronger relative mechanical response, as shown in Figs. 3a–o. Figure 3p compares the undeformed configuration ($\varepsilon = 0\%$) with the compressed state under a 5 mm displacement, corresponding to a nominal compressive strain of 6.6%. On Day 1, the fungal phase showed approximately 8–10% areal coverage, with localized inoculum and limited continuity across the bow-tie apertures (Fig. 3a). The corresponding modulus and density were $E = 0.712$ MPa and $\rho = 0.335$ g $cm^{-3}$, respectively (Fig. 3k). By Day 5, early bridging increased the coverage to approximately 18–22%, while $E$ increased to 0.740 MPa and the density decreased to 0.324 g $cm^{-3}$ (Figs. 3b,l). On Day 10, network consolidation produced approximately 30–35% coverage, were $E = 0.763$ MPa and $\rho = 0.312$ g $cm^{-3}$ (Fig. 3c,m). By Day 20, the fungal network had thickened along the curved ligaments and across adjacent apertures, increasing the coverage to approximately 45–50%, with $E = 0.770$ MPa and $\rho = 0.288$ g $cm^{-3}$ (Fig. 3d,n). On Day 30, the specimen exhibited mature colonization with approximately 60–65% coverage and continuous fibrous pathways across the architecture (Fig. 3e). The modulus reached 0.821 MPa, while the density decreased to 0.281 g $cm^{-3}$ (Figs. 3e,o). These values correspond to a 15.3% increase in modulus and a 16.3% decrease in effective density relative to Day 1. The measured structural stiffness values for MycoMM-β were 20.27, 21.38, 20.23, 22.93, and 23.75 N $mm^{-1}$ on Days 1, 5, 10, 20, and 30, respectively. As in MycoMM-α, a temporary reduction was observed on Day 10, followed by continued stiffening through Day 30. The final stiffness was 17.2% higher than the Day 1 value, supporting the modulus-based conclusion that fungal colonization progressively increased the load-transfer capacity of the lattice. To provide a mechanistic interpretation of the growth-dependent compressive response, we further developed a reduced-order analytical model for MycoMM-β. Analytical modeling was focused on MycoMM-β because it serves as the principal architecture for the subsequent self-healing, dormancy–reactivation, and energy harvesting studies and exhibits a stronger inverse-Ashby trajectory than MycoMM-α. Its bow-tie topology also contains recurring L-shaped and horizontal beam-like load paths that permit a transparent reduced-order representation. MycoMM-α serves primarily as the baseline architecture and biological-control platform, and its more distributed deformation field would require a separate architecture-specific model beyond the scope of the present first-order analysis. The MycoMM-β architecture is decomposed into an L-shaped frame, denoted Model I, and a guided horizontal beam, denoted Model II, as illustrated in Supplementary Fig. S2k. Accounting for both bending and shear deformation, their equivalent stiffnesses are expressed as

$$K_I(t) = \left[\frac{L^3(H+L)}{3\mathcal{B}(t)(H+4L)} + \frac{L}{\mathcal{S}(t)}\left(1+\frac{9L^3}{H(H+4L)^2}\right)\right]^{-1} \tag{3}$$

and

$$K_{II}(t) = \left[\frac{L^3}{12\mathcal{B}(t)} + \frac{L}{\mathcal{S}(t)}\right]^{-1} \tag{4}$$

where $H$ and $L$ are the characteristic vertical and horizontal member lengths, respectively, and $\mathcal{B}(t)$ and $\mathcal{S}(t)$ are the growth-dependent effective flexural and shear rigidities. The fungal contribution to these rigidities is obtained independently from compression tests of cubic fungal-composite specimens at the corresponding growth days. The specimens and stress–strain responses are presented in Supplementary Fig. S1. The architecture-level theoretical stiffness is calculated as:

$$k_{\beta}^{\mathrm{th}}(t) = \eta_{\beta} \frac{K_{I}(t)+2K_{II}(t)}{3} \tag{5}$$

where the numerator represents one Model-I and two Model-II contributions within a representative row, and the denominator accounts for the three repeating rows along the loading direction. $\eta_{\beta}$ is a dimensionless row-deformation transfer factor that accounts for the relationship between the global axial displacement and the deformation of the representative structural row. The resulting theoretical trends are compared with the experimental responses in Fig. 3k–o. The complete derivation, model assumptions, and parameter definitions are provided in Materials and Methods. Because the model assumes small-deformation linear beam behavior and spatially uniform reinforcement, it provides a first-order interpretation of stiffness evolution rather than a complete representation of the nonlinear response at large compressive strains. The theoretical modulus follows the experimental growth-dependent trend and slightly underpredicts the measured values at all time points, with deviations of approximately 2.4–8.1%. The theoretical response remains linear because the reduced-order model assumes small-deformation, linear-elastic beam behavior with constant effective material properties at each growth day and does not account for geometric nonlinearity, progressive contact, or member rotation.

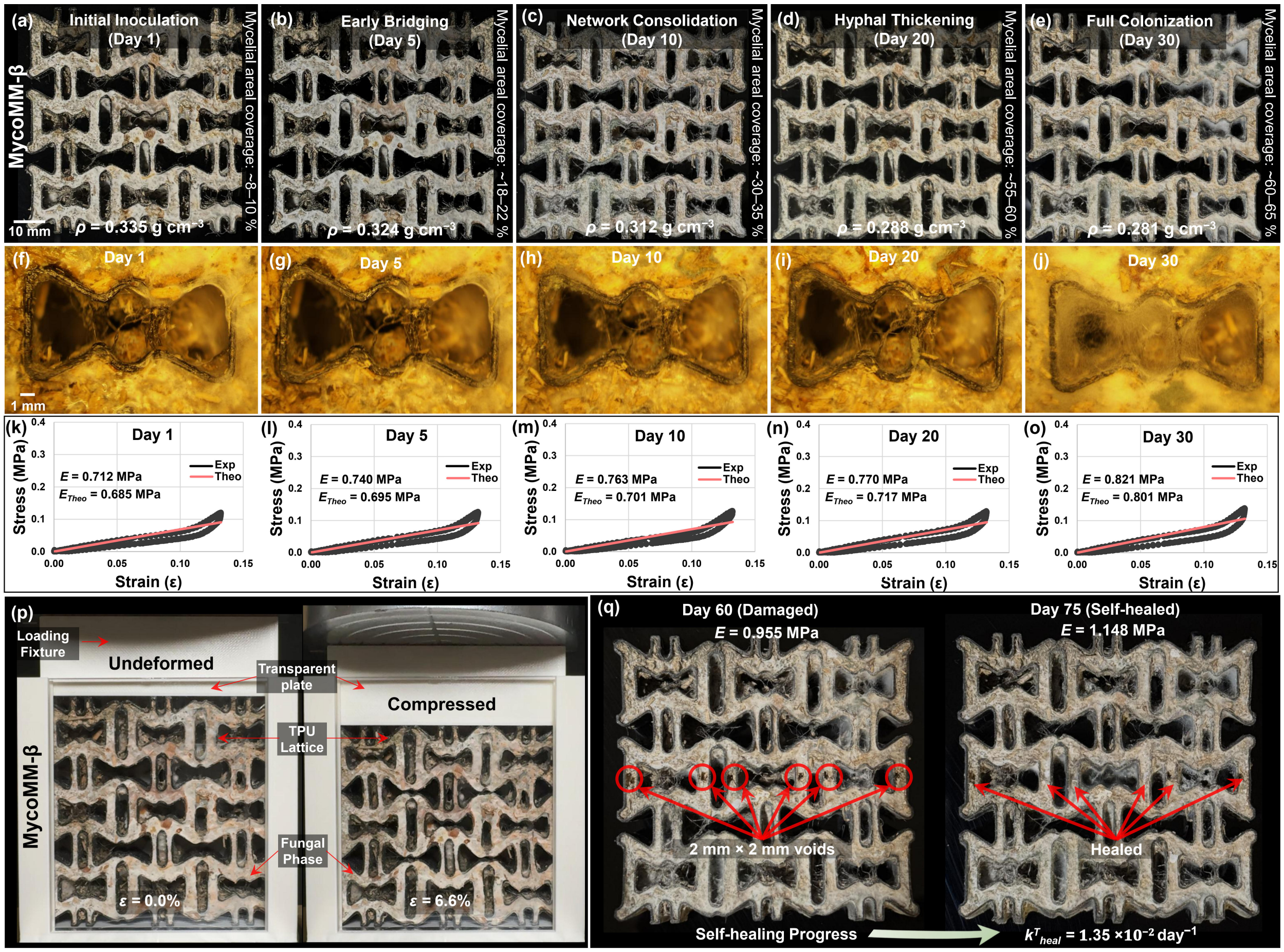

**Fig. 3 | Growth-mediated stiffening, theoretical prediction, and self-healing of MycoMM-β.** **(a–e)** Macroscopic images of MycoMM-β after 1, 5, 10, 20, and 30 days of fungal growth, showing the progression from initial inoculation to early bridging, network consolidation, hyphal thickening, and full colonization. Scale bar, 10 mm. **(f–j)** Representative microscopic images showing progressive fungal growth, bridging, and consolidation within the re-entrant lattice features over the same period. Scale bar, 1 mm. **(k–o)** Representative experimental and theoretically predicted compressive stress–strain responses on Days 1, 5, 10, 20, and 30. The experimental effective modulus increased from 0.712 MPa on Day 1 to 0.821 MPa on Day 30, while the corresponding theoretical values increased from 0.685 to 0.801 MPa. **(p)** Representative MycoMM-β specimen in the undeformed state, $\varepsilon = 0\%$, and under 5 mm of compression, corresponding to a nominal compressive strain of $\varepsilon = 6.6\%$. **(q)** Self-healing response following the introduction of six 2 mm × 2 mm voids along the central load-bearing region on Day 60. The damage reduced

the effective modulus to 0.955 MPa. After 15 additional days of growth, fungal bridging and partial closure of the damaged regions increased the modulus to 1.148 MPa on Day 75, corresponding to a temporal healing adaptation coefficient of $k_{\text{heal}}^{T}$ = 1.35×10 $\text{day}^{-1}$.

The inverse-Ashby evolution of both architectures is summarized in Figs. 2q,r. In Fig. 2q, the lattices enter the regime defined by $\bar{\rho} < 1$ and $T = \Delta E/E_0 > 0$, indicating a simultaneous decrease in relative density and increase in stiffness with respect to the Day 1 condition. MycoMM-α followed a moderate upward-left trajectory and reached $\bar{\rho} = 0.866$ and $T = 7.7\%$ on Day 30. MycoMM-β exhibited a stronger adaptive trajectory, reaching $\bar{\rho} = 0.837$ and $T = 16.3\%$. The control point representing the absence of biological adaptation remained near $T = 0$, emphasizing that the observed trajectories were associated with the living phase rather than with the static polymer architecture alone (Fig. 2p). Figure 2r maps the same behavior in the $E$–$\rho$ plane and quantifies it using the inverse-Ashby coefficient, $k_{\text{inv}}$, according to $dE/E = -k_{\text{inv}}\, d\rho/\rho$. Based on the endpoint trajectories, MycoMM-α exhibited $k_{\text{inv}} = 0.52$, whereas MycoMM-β reached $k_{\text{inv}} = 0.80$ (Fig. 2r). The larger value for MycoMM-β indicates that its topology converted density reduction into stiffness gain more effectively than MycoMM-α. This distinction cannot be attributed solely to visible fungal coverage, because MycoMM-α exhibited the greater final areal coverage. Instead, the result suggests that the bow-tie architecture of MycoMM-β positioned fungal bridges and consolidated regions along more mechanically active deformation pathways. Growth within these regions more effectively restricted local rotation, stabilized compliant apertures, and improved load transfer. In MycoMM-α, fungal colonization was more extensive, but a smaller proportion of the growth appears to have intersected the dominant load-bearing mechanisms.

To assess whether the observed mass loss and mechanical adaptation were primarily associated with active biological metabolism rather than passive moisture evaporation, polymer drift, filler compaction, or repeated handling, we compared the living MycoMM-α lattice with a moisture-matched, heat-killed control. MycoMM-α was selected because the available MycoMM-β specimens were reserved for the self-healing and dormancy–reactivation experiments. The fungal inoculum was rendered nonviable by thermal treatment at 75 °C for 90 min, cooled to room temperature under aseptic conditions, and introduced into the lattice grooves using the same procedure applied to the living specimens. The control lattice was maintained under the same incubation and testing schedule as the living lattices and housed within a sealed polymer enclosure placed inside an insulated chamber to establish a closed microenvironment. The specimen was misted daily with 1 mL of sterile water, following the exact same hydration protocol used for the living lattices. The low hydration volume and sealed microenvironment were intended to limit uncontrolled evaporative losses and reduce hydration-related differences between the living and nonliving conditions. The heat-killed control exhibited only minor changes over 30 days. Its $E$ increased from 1.686 MPa on Day 1 to 1.704 MPa on Day 30, corresponding to a 1.1% increase, while its effective density decreased from 0.374 to 0.371 g $\text{cm}^{-3}$, corresponding to a 0.6% reduction (Fig. S2, Supplementary Materials). These limited changes are consistent with passive effects such as moisture redistribution within the nonliving filler, slight settling or compaction inside the grooves, and repeated fixture contact during testing. Because the fungal phase was nonviable, it could not actively consume the nutrient or lignocellulosic substrate, extend new hyphae, form additional bridges, or reinforce the lattice through growth-mediated interfacial consolidation. The nearly unchanged mechanical and density responses of the heat-killed control contrast with the pronounced upward-left trajectory of living MycoMM-α in Fig. 2q,r. Over the same 30-day period, the effective density of the living lattice decreased by 13.6%, compared with only 0.8% for the nonliving control. This substantial difference indicates that passive evaporation alone is insufficient to explain the density reduction observed in the living lattice. Because the living and nonliving specimens incorporated the same TPU architecture, followed the same hydration and testing protocols, and were maintained under comparable closed environmental conditions, time-dependent polymer relaxation, passive moisture loss, and testing-induced drift would also be expected to appear in the control response. The minimal evolution of the heat-killed control supports a contribution from active biological processes to the measured response. However, identical water addition does not guarantee identical internal moisture content because living and nonliving fungal systems can differ in water uptake, retention, transport, and metabolic water exchange. The present study therefore does not fully separate metabolic mass loss from moisture-dependent stiffening, which will require direct gravimetric dry-mass and moisture measurements. The complete stress–strain and density responses of the nonliving control are provided in the Supplementary Materials.

## Growth-mediated self-healing and stiffness recovery

We show that integrating a viable fungal network enables biologically driven stiffness recovery after damage. To examine this self-healing capability, we evaluate MycoMM-β, whose bow-tie architecture allows repeatable localized damage without triggering immediate global instability. Two complementary damage modes were investigated: localized node removal and macroscopic ligament cutting. Together, these tests assessed the ability of fungal regrowth to restore mechanical function after both distributed material loss and disruption of a primary load-bearing pathway. The same MycoMM-β specimen used in the initial 30-day colonization study was allowed to mature for an additional 30 days. During this period, its $E$ increased from 0.821 MPa on Day 30 to 1.225 MPa on Day 60 (Fig. S3, Supplementary Materials). This continued stiffening reflects the nonlinear development of the fungal network. During the initial growth period, colonization was dominated by attachment, surface spreading, and the formation of early hyphal bridges within the lattice grooves. Between Days 30 and 60, the established network further densified, bridged apertures more effectively, strengthened the fungal–TPU interfaces, and consolidated mechanically active load-transfer pathways. The greater stiffening during this later period therefore likely marks a transition from initial colonization to formed mechanically connected pathways rather than only a superficial surface layer. The Day 60 specimen was used as the intact reference state for the self-healing experiments. In the localized node-removal test, six 2.0 mm × 2.0 mm regions were removed along the central load-bearing pathway, producing controlled material loss without destabilizing the full lattice, as shown in Fig. 3p. Immediately after damage, the effective modulus decreased from 1.225 to 0.955 MPa, corresponding to a 22.0% reduction. The specimen was then returned to growth-supporting conditions. During the following 15 days, *G. lucidum* hyphae extended into and across the damaged regions, reconnected separated fungal domains, and partially restored mechanical continuity, as shown in Fig. 3q. The modulus increased to 1.148 MPa, corresponding to recovery of approximately 71.5% of the stiffness lost during damage and restoration to 93.7% of the intact Day 60 modulus. The average modulus recovery rate was approximately 0.0129 MPa $day^{-1}$. The temporal healing adaptation coefficient $k_{\text{heal}}^{T}$ was calculated using Eq. (2) and determined to be $1.35 \times 10^{-2}$ $day^{-1}$. Image analysis of the six damaged regions showed approximately 72%±8% area closure, in close agreement with the mechanically measured recovery. As seen in Fig. 3q, dense hyphal bridging and cohesive regrowth across the damaged regions, indicating that the regenerated fungal phase formed mechanically connected pathways rather than only a superficial surface layer.

A second experiment evaluated recovery after disruption of a primary load-bearing ligament. A 1.0 mm × 1.6 mm notch was introduced into the same specimen after completion of the localized healing test, as shown in Fig. 4a. Before cutting, the modulus was 1.148 MPa. The notch reduced the modulus to 0.816 MPa, corresponding to a 28.9% reduction. After an additional 15 days of regrowth, the modulus increased to 0.988 MPa, as shown in Fig. 4b. This represents recovery of approximately 51.8% of the stiffness lost through cutting and restoration to 86.1% of the pre-cut modulus. The corresponding $k_{\text{heal}}^{T}$ was $1.41 \times 10^{-2}$ $day^{-1}$. The stress–strain responses for the self-healing experiments are provided in the Supplementary Materials. Although the fraction of lost stiffness recovered after ligament cutting was lower than that obtained after localized node removal, the two experiments produced similar values of $k_{\text{heal}}^{T}$. This agreement suggests a reproducible biological recovery rate under the tested growth conditions, even though the ultimate extent of restoration depended strongly on the type and severity of damage. The greater recovery following localized node removal can be attributed to the ability of the fungal network to bridge and partially refill discrete cavities while the surrounding TPU load paths remained intact. In contrast, the ligament cut directly severed a primary polymer load-bearing member. Fungal regrowth could reconnect the biological phase and reinforce the damaged region, but it could not fully replace the stiffness of the removed TPU ligament. The agreement among visual closure, hyphal bridging, modulus recovery, and the calculated healing coefficients supports the conclusion that the measured recovery arose from active fungal regrowth rather than passive compaction or moisture redistribution. These findings demonstrate that MycoMM-β can partially restore mechanical performance after both localized and ligament-level damage through intrinsic biological regrowth. The recovery occurs without externally supplied repair material or direct mechanical intervention, although suitable hydration, nutrient availability, and incubation conditions remain necessary to sustain fungal activity.

## Dormancy-mediated stabilization and mechanical reactivation

A key feature of an ELMM is the ability to enter a low-activity state for storage and later resume functional evolution. We evaluated this dormancy–reactivation behavior using the same MycoMM-β specimen previously subjected to the self-healing experiments. At the start of the dormancy study, corresponding to Day 90, the specimen had an effective lattice modulus of $E = 0.988$ MPa. Dormancy was induced by withholding moisture and nutrients for 30 days under clean, sealed storage conditions intended to suppress metabolic activity while preserving fungal viability. After this period, corresponding to Day 120, the modulus changed only slightly from 0.988 to 0.993 MPa, representing an increase of approximately 0.5% (Fig. 4c, top). The dormant specimen is shown in the Supplementary Materials. The near-constant stress–strain response indicates that active stiffness evolution was effectively paused during storage. The small residual increase is more likely associated with passive processes, including moisture redistribution, reduced water-induced plasticization, and mild consolidation of the pre-existing fungal network, rather than continued growth. The dormant lattice was subsequently reactivated by supplying sterile water and nutrient through the built-in groove network under aseptic conditions, followed by restoration of the original incubation environment for an additional 30 days. By Day 150, the stress–strain response had steepened and the effective modulus increased from 0.993 to 1.082 MPa, corresponding to a 9.0% increase during reactivation (Fig. 4c, bottom). This renewed stiffening confirms that the fungal network remained viable during dormancy and was capable of resuming its mechanical contribution after rehydration and feeding.

The post-reactivation stiffness increase was smaller than the 15.3% increase measured during the initial Day 1–30 colonization period and the approximately 49% increase observed between Days 30 and 60. This reduced response is consistent with the advanced maturity of the specimen before dormancy. By Day 90, many of the primary hyphal bridges, interfacial contacts, and mechanically effective load paths had already formed. Reactivation therefore likely promoted renewed local growth, secondary network densification, and additional interface consolidation rather than recreating the initial percolation process. These results demonstrate that dormancy can temporarily arrest the mechanical evolution of MycoMM-β without appreciable degradation of its existing stiffness, while subsequent rehydration and nutrient supply restore fungal activity and produce further mechanical adaptation. The dormancy–reactivation cycle therefore provides a practical route for pausing and restarting biological function in an already matured ELMM.

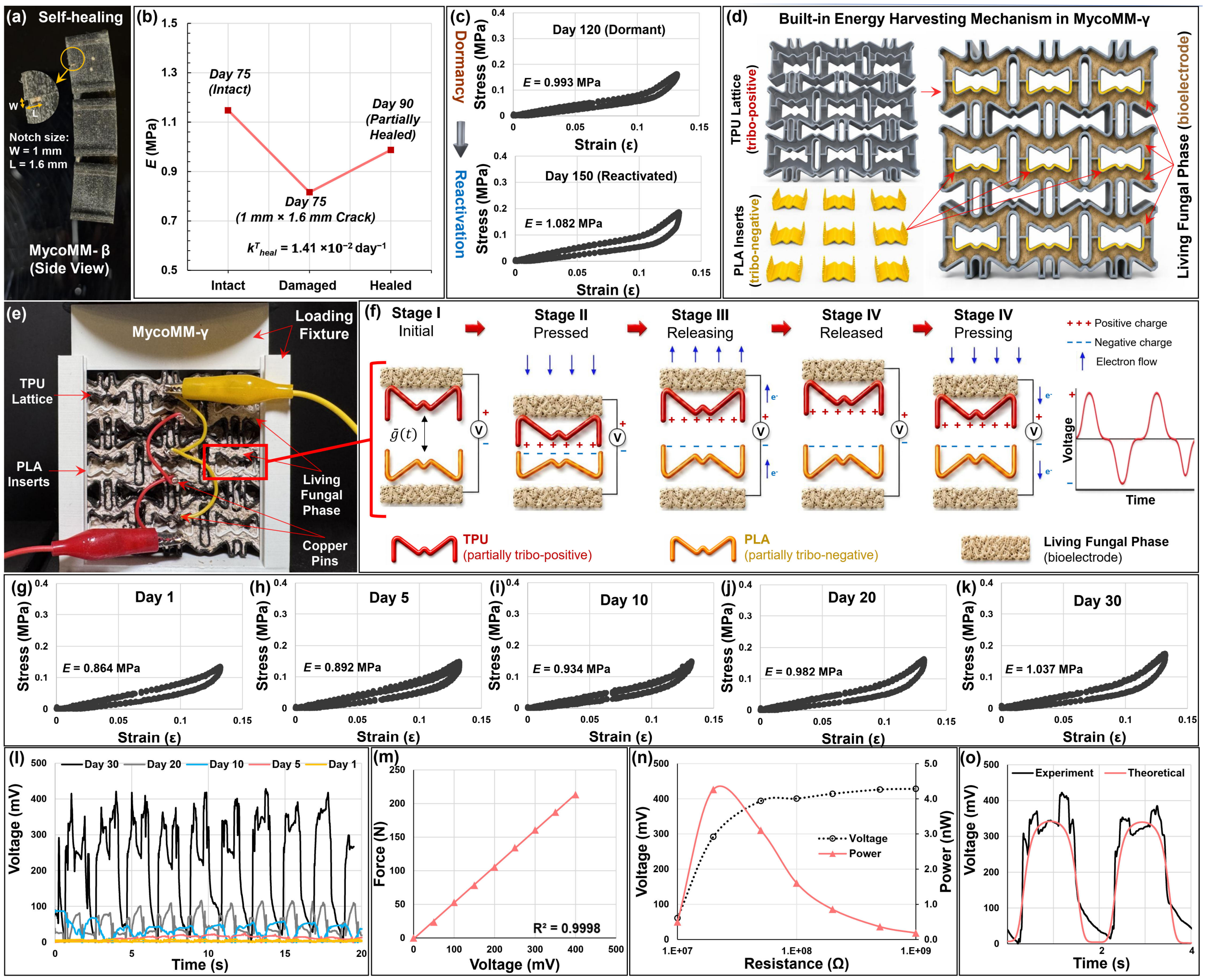

**Fig. 4 | Self-healing, dormancy–reactivation, and biohybrid electromechanical functionality of engineered living mechanical metamaterials. (a)** Side view of MycoMM-β showing the 1.0 mm × 1.6 mm notch introduced through a primary load-bearing ligament for the macroscopic self-healing experiment. **(b)** Evolution of the effective lattice modulus before damage, immediately after notching, and after 15 days of fungal regrowth. The modulus decreased from 1.148 to 0.816 MPa after damage and recovered to 0.988 MPa, corresponding to $k_{\text{heal}}^{T}$ = 1.41 × $10^{-2}$ $day^{-1}$. **(c)** Representative cyclic stress–strain responses of the same MycoMM-β specimen after 30 days of dormancy and after

subsequent reactivation. The modulus remained nearly unchanged during dormancy, $E$ = 0.994 MPa at Day 120, and increased to $E$ = 1.082 MPa after 30 days of rehydration and nutrient supply at Day 150. **(d)** Built-in energy-harvesting architecture of MycoMM-γ, comprising a TPU lattice, PLA contact inserts, and a living fungal phase integrated within the groove network. **(e)** Experimental configuration showing the MycoMM-γ lattice, loading fixture, TPU framework, PLA inserts, fungi-filled grooves, and copper-pin electrodes. **(f)** Operating sequence of the biohybrid contact–separation and sliding TENG during cyclic compression and release, together with the corresponding alternating voltage response. **(g–k)** Representative cyclic stress–strain responses of MycoMM-γ on Days 1, 5, 10, 20, and 30, showing an increase in effective modulus from 0.864 to 1.037 MPa during fungal colonization. **(l)** Voltage–time responses at different growth stages, demonstrating a marked increase in output with maturation of the fungal network. **(m)** Day 30 force–voltage response showing a monotonic increase in generated voltage with compressive force. **(n)** Load-dependent voltage and power at Day 30, with a maximum power of approximately 4.26 nW at 20 MΩ. **(o)** Comparison between the experimental Day 30 voltage response and the prediction of the gap-based V–Q–x model.

## Biohybrid energy harvesting and force transduction

The conductive nature of hydrated fungal networks provides an enabling pathway for biohybrid nano-energy harvesting, particularly in triboelectric nanogenerator (TENG) systems [30]. To verify this concept, we used MycoMM-β as the structural basis because its bow-tie architecture and integrated groove network enable localized contact-separation, relative sliding, and electrode integration with minimal disruption to fungal colonization. Targeted material modifications were then introduced to create an electromechanically active variant, MycoMM-γ. The primary lattice framework was fabricated from TPU, while polylactide (PLA) inserts were incorporated as complementary triboelectric contact layers. Based on their relative positions in the triboelectric series [30,31], TPU acts as the more tribo-positive material and PLA as the more tribo-negative material, promoting charge generation during repeated contact and separation, as illustrated in Figs. 4d–f. PLA was selected not as the most triboelectrically optimized material, but as a printable, mechanically compatible material that provides sufficient triboelectric contrast with TPU for proof-of-concept charge generation. This design allowed mechanical deformation, fungal colonization, and triboelectric charge generation to be integrated within the same living lattice.

The objective of MycoMM-γ was to demonstrate that a printable living mechanical metamaterial can simultaneously support adaptive stiffening, energy harvesting, and self-sensing, rather than to maximize TENG output. Before introducing the fungal phase, the built-in groove network was filled with a silicone composite containing 1% carbon nanotubes by weight to validate the underlying TENG mechanism independently of fungal bioelectric activity. The silicone composite configuration for MycoMM-γ and the corresponding electrical results are provided in the Supplementary Materials. As shown in Fig. S2, the persistence of a strong loading-synchronized output under cyclic contact–separation in this nonliving conductive configuration confirms that the measured signal originates from the designed triboelectric mechanism rather than solely from spontaneous fungal electrical activity. The fungal phase was subsequently introduced into the same groove network, where it contributed to biological growth, interfacial formation, moisture-dependent conductivity, and electromechanical signal collection. In this configuration, the TPU–PLA contact pair provides the triboelectric source, while the hydrated fungal phase functions as a biohybrid conductive network and interfacial medium. Accordingly, the fungal component does not generate the triboelectric effect itself. Its distinctive contribution is that the electrical collection pathway remains biologically active and evolves concurrently with the mechanical state of the living material, whereas the silicone-CNT control provides only a static conductive pathway.

The electromechanical response of MycoMM-γ is governed by a biohybrid contact-separation TENG mechanism shown in Fig. 4d. During cyclic axial compression, deformation of the bow-tie unit cells reduces the local TPU-PLA gap and promotes contact or near-contact between the triboelectric surfaces. Relative contact and sliding at the TPU-PLA interface generate charge separation, producing an electrostatic potential difference that is accessed through the fungal/electrode pathways. Copper pins inserted into the fungi-filled grooves provide electrical contact to the living regions and enable signal collection from the biohybrid electrode network. During unloading, the TPU-PLA gap reopens, the capacitance decreases, and the induced potential changes direction, producing an alternating voltage response. Because deformation within each bow-tie unit cell is spatially nonuniform, the strongest electromechanical activation is expected near the central TPU-PLA region, where the local gap approaches closure, while the side regions remain partially open and contribute weaklier. Thus, the measured voltage reflects the combined effects of triboelectrification, localized gap closure, contact pressure evolution, charge redistribution, and signal collection through the hydrated fungal network. At the lattice level, MycoMM-γ contains three mechanically active rows, each incorporating three unit cell TENG regions. Each row was instrumented using a dedicated pair of copper pin electrodes inserted into the mycelium-filled grooves and secured to the back of the TPU lattice to minimize motion artifacts during measurements. This configuration enabled row-level voltage readout from comparable positions across the lattice. The external wiring connected the active rows to obtain the overall output signal from the biohybrid TENG array. Open-circuit voltage, short-circuit current, and stress-strain response were recorded during cyclic loading at 0.5 Hz over the 30-day growth period. To prevent moisture-induced triboelectric charge dissipation at the polymer interfaces, all electromechanical characterizations were deliberately conducted in ambient laboratory conditions immediately after removing the specimens from the 70% relative humidity incubation chamber. Displacement-controlled loading was used throughout the electromechanical tests so that the same deformation level was applied at each time point, enabling comparison of voltage evolution as a function of biological maturation rather than differences in imposed displacement.

To establish the baseline mechanical response of the printed architecture, the uncolonized MycoMM-γ lattice was tested and exhibited an $E$ of 0.754 MPa (Fig. S1, Supplementary Materials). Its modulus remained within 0.5% of the initial value after 30 days under the same incubation and hydration conditions. Following colonization, MycoMM-γ exhibited the same inverse-Ashby trajectory observed in MycoMM-α and MycoMM-β, with the strongest architecture-dependent response. The representative stress–strain loops progressively steepened with fungal growth (Fig. 4g–k). Micrographs showing the growth progression of MycoMM-γ from Day 1 to Day 30 are presented in Supplementary Fig. S3. The $E$ increased from 0.864 MPa on Day 1 to 1.037 MPa on Day 30, corresponding to a 20.0% increase, while the effective density decreased from 0.336 to 0.299 g $cm^{-3}$, corresponding to an 11.0% reduction. The associated structural stiffness values were 26.87, 27.10, 26.85, 28.38, and 29.29 N $mm^{-1}$, on Days 1, 5, 10, 20, and 30, respectively (Fig. S3, Supplementary Materials). Although a small decrease occurred on Day 10, the overall stiffness increased by approximately 9.0% from Day 1 to Day 30. The resulting endpoint inverse-Ashby coefficient was approximately $k_{\text{inv}} = 1.54$, exceeding those measured for MycoMM-β and MycoMM-α. This response indicates that the MycoMM-γ architecture converted fungal growth and density reduction into mechanically effective connectivity more efficiently than the other two designs. The voltage response also increased markedly with colonization, as shown in Fig. 4l. At 0.5 Hz, the early growth stages produced relatively weak and less stable signals, consistent with incomplete fungal continuity and immature fungi–polymer interfaces. The filtered peak-to-peak voltage increased from approximately 10 mV on Day 1 to 29 mV on Day 5 and 99 mV on Day 10. The increase was smaller between Days 10 and 20, with the output rising from 99 to 128 mV, suggesting a transitional period in which improved electrical continuity competed with moisture redistribution, interfacial rearrangement, and possible charge leakage. By Day 30, the voltage reached approximately 420 mV, corresponding to a 42-fold increase relative to Day 1. Video S3 shows the deformation of MycoMM-γ and the representative wired and wirelessly received signals. The increase in voltage was consistent with both maturation of the fungal electrode network and the measured increase in mechanical stiffness. Because the loading was displacement-controlled, the stiffer Day 30 lattice likely developed greater contact force and more stable TPU–PLA contact under the same imposed displacement, thereby increasing the effective contact area and triboelectric output. The Day 30 force–voltage response further demonstrated the self-sensing capability of MycoMM-γ. As the compressive force increased from approximately 0 to 215 N, the voltage increased from near zero to approximately 420 mV, as shown in Fig. 4m. A linear approximation over this range gives a sensitivity of approximately 1.95 mV $N^{-1}$. This monotonic trend indicates that the Day 30 lattice functioned as an integrated self-sensing structure, where deformation of the full architecture produced a measurable electrical output. The fluctuations observed near the experimental voltage maxima are attributed primarily to nonuniform and asynchronous activation of the nine-unit cell TENG regions. Although the global displacement approaches its maximum, localized TPU–PLA contact, sliding, pressure redistribution, and fungi–polymer electrical pathways continue to evolve. Since the TENG response is highly sensitive to real contact area and local separation distance, these microscale changes produce fluctuations around the overall voltage envelope. Variations in fungal hydration, ionic conductivity, and interfacial contact resistance may provide additional contributions.

We also analyzed the electrical power output at Day 30, when the triboelectric response was more stable than in the early growth period. The results are shown in Fig. 4n. External load resistances ranging from 10 MΩ to 1 GΩ were applied to determine the load-dependent behavior. As expected for a TENG-based system, the measured voltage increased with load resistance and approached the open-circuit response, whereas the apparent peak-to-peak output power reached a maximum of 4.26 nW at 20 MΩ, corresponding to a load voltage of 292 mV. Beyond this point, voltage increased marginally, whereas the larger external resistance reduced delivered power, producing the characteristic load-matching response. Although the absolute power level remains low, it is sufficient for proof-of-concept self-powered sensing, where the signal is used as an intrinsic readout of deformation, growth state, or damage rather than as a continuous power supply. Future designs could increase output by enlarging the active contact area, increasing the number of triboelectric unit cells, using multilayer or stacked lattice architectures, optimizing the triboelectric material pair, improving contact pressure and separation distance, reducing moisture-induced leakage through encapsulation and environmental control, and matching the external load to the internal impedance of the living TENG. Larger lattice networks are also expected to increase total harvestable power because multiple active contact sites can contribute collectively, although scaling may not be perfectly linear due to phase mismatch, nonuniform contact, parasitic capacitance, and leakage across hydrated biological regions. These results establish the operating window for living-lattice energy harvesting and suggest potential applications in low-power event detection, damage-state monitoring, growth-state tracking, passive load mapping, and intermittent wake-up signaling for distributed biohybrid sensor networks.

Furthermore, we developed a theoretical gap-based voltage-charge-displacement (V-Q-x) model for MycoMM-γ. The lattice was modeled as a distributed, series-connected TENG array. it contains three mechanically active rows, and each row includes three unit cell TENGs. Within each row, the fungi-filled electrode regions are electrically connected. Accordingly, the three unit cells in a row were treated as parallel subunits. The three rows were then connected in series through the external wiring, allowing the row-level voltage contributions to add. Assuming nominally identical unit cells, the capacitance increase caused by the three parallel cells in each row is approximately balanced by the capacitance reduction associated with the three series-connected rows. Under high-impedance measurement conditions, we developed the following contact-dominated forward model to approximate the voltage response:

$$V_R(t) = V_{\text{base},0} + b_1(t - t_{\text{start}}) + V_{\text{amp}}\alpha(t) \tag{6}$$

where $V_{\text{R}}(t)$ is the voltage measured across the data acquisition input resistance ($R$), $V_{\text{base},0}$ is the baseline voltage at the beginning of the fitting window, $b_1$ accounts for slow baseline drift, $t_{\text{start}}$ is the first time point of the analyzed window, and $V_{\text{amp}}$ is the fitted equivalent voltage amplitude of the complete series-connected lattice. Here, $\alpha(t)$ is a smooth Hill-type contact-growth function defined for effective electromechanical activation of the fungi-polymer:

$$\alpha(t) = \frac{(\delta(t)/\delta_c)^\beta}{1+(\delta(t)/\delta_c)^\beta} \tag{7}$$

where $\delta_c$ and $\beta$ represent the characteristic gap closure required for interfacial activation and the sharpness of the contact-growth response, respectively. $\delta$ is the average local gap estimated as:

$$\bar{g}(t) = g_0 - \eta_g \frac{u(t)}{3} \tag{8}$$

where $g_0$, $\eta_g$ and $u$ represent the initial average gap between the layers taken based on the groove geometry of the lattice, the effective gap-transfer factor, and the global displacement, respectively. $\eta_g$ relates the global lattice displacement to the local change in separation at the triboelectric interface. A value of $\eta_{\text{g}} = 1.0$ is adopted as a first-order approximation for the present geometry. A detailed derivation of the model, together with the capacitance formulation, closure fraction, contact-growth function, and parameter assumptions, is presented in the Materials and Methods section. The theoretical prediction and experimental voltage response at Day 30 are compared in Fig. 4o. The model shows reasonable agreement with the measured response, with an experimental peak voltage of approximately 420 mV and a predicted peak voltage of approximately 342 mV. The lower predicted value is expected because the reduced model represents the unit-cell deformation using an average TPU-PLA gap and does not fully capture the localized near-closure of the central region, nonuniform contact pressure, partial sliding, or asynchronous activation of the nine unit-cell TENG regions. These effects can locally enhance the measured voltage beyond the response predicted by the average-gap approximation. The fungal electrode network also exhibits complex biological and electrical behavior that cannot be fully represented by a reduced analytical model. During early growth stages, the voltage response may be unstable because the fungal network is still developing and can exhibit nonuniform growth, variable hydration, incomplete electrical continuity, and time-dependent interfacial contact. Such transient biological effects are unlikely to be captured accurately by a simple V-Q-x formulation. Accordingly, the present model should be interpreted as a simplified physics-guided description of the dominant gap-controlled voltage envelope rather than a fully predictive model across all growth stages. For future applications, the framework would be most reliable when calibrated using a limited set of experimental measurements and then applied to related loading conditions or subsequent growth states.

## Self-powered wireless field-coupled sensing from ELMMs

TENG-enabled systems convert mechanical deformation into an electrical signal through contact electrification and strain-induced changes in polarization [33,34]. In the present configuration, cyclic contact and separation of the TPU–PLA interfaces produce a time-varying electric displacement field that can couple capacitively to a nearby receiving electrode. This field-mediated response enables remote detection of the mechanically generated signal without an onboard battery, antenna, or conventional telemetry circuit. The electric displacement vector for the TENG-enabled lattice can be expressed using the expanded Maxwell formulation as [34]:

$$\mathrm{D} = \varepsilon_0 \mathrm{E}_{\mathrm{field}} + \mathrm{P} + \mathrm{P}_s \tag{9}$$

where $\varepsilon_0$ is the vacuum permittivity, $\mathrm{E}_{\mathrm{field}}$ is the electric field, , $\mathrm{P}$is the conventional dielectric polarization, and $\mathrm{P}_s$ represents the polarization associated with triboelectric surface charges generated at the TPU–PLA interfaces. The corresponding Maxwell displacement-current density is [34]:

$$\mathrm{J}_{\mathrm{D}} = \frac{\partial \mathrm{D}}{\partial t} = \varepsilon_0 \frac{\partial \mathrm{E}_{\mathrm{field}}}{\partial t} + \frac{\partial \mathrm{P}}{\partial t} + \frac{\partial \mathrm{P}_s}{\partial t} \tag{10}$$

During cyclic deformation, repeated contact and separation at the TPU–PLA interfaces alter both the electric field and polarization, generating a time-dependent displacement current that can be detected by a nearby receiving electrode. The conceptual wireless transmission mechanism is illustrated in Fig. 5a. Wireless measurements were performed using MycoMM-γ after completion of the preceding compression experiments. The specimen was supplied with water and nutrient and allowed to rest for one additional day before testing. A 5 mm displacement-controlled loading amplitude was then applied at 0.5 Hz. The voltage generated by the lattice was recorded simultaneously through a direct wired connection and through a 4.8 cm × 3.2 cm copper charge receiver coil positioned at separation distances of 3, 5, 10, and 20 cm. The experimental arrangement, including the compressed living lattice, loading fixture, and receiving electrode, is shown in Fig. 5b. The wired peak-to-peak voltage remained relatively stable throughout the distance-dependent measurements, ranging from approximately 512 to 552 mV. This consistency indicates that the source output of MycoMM-γ remained stable during the measurement sequence and that the observed changes in the wireless response arose primarily from the receiving distance rather than from temporal drift in the device output.

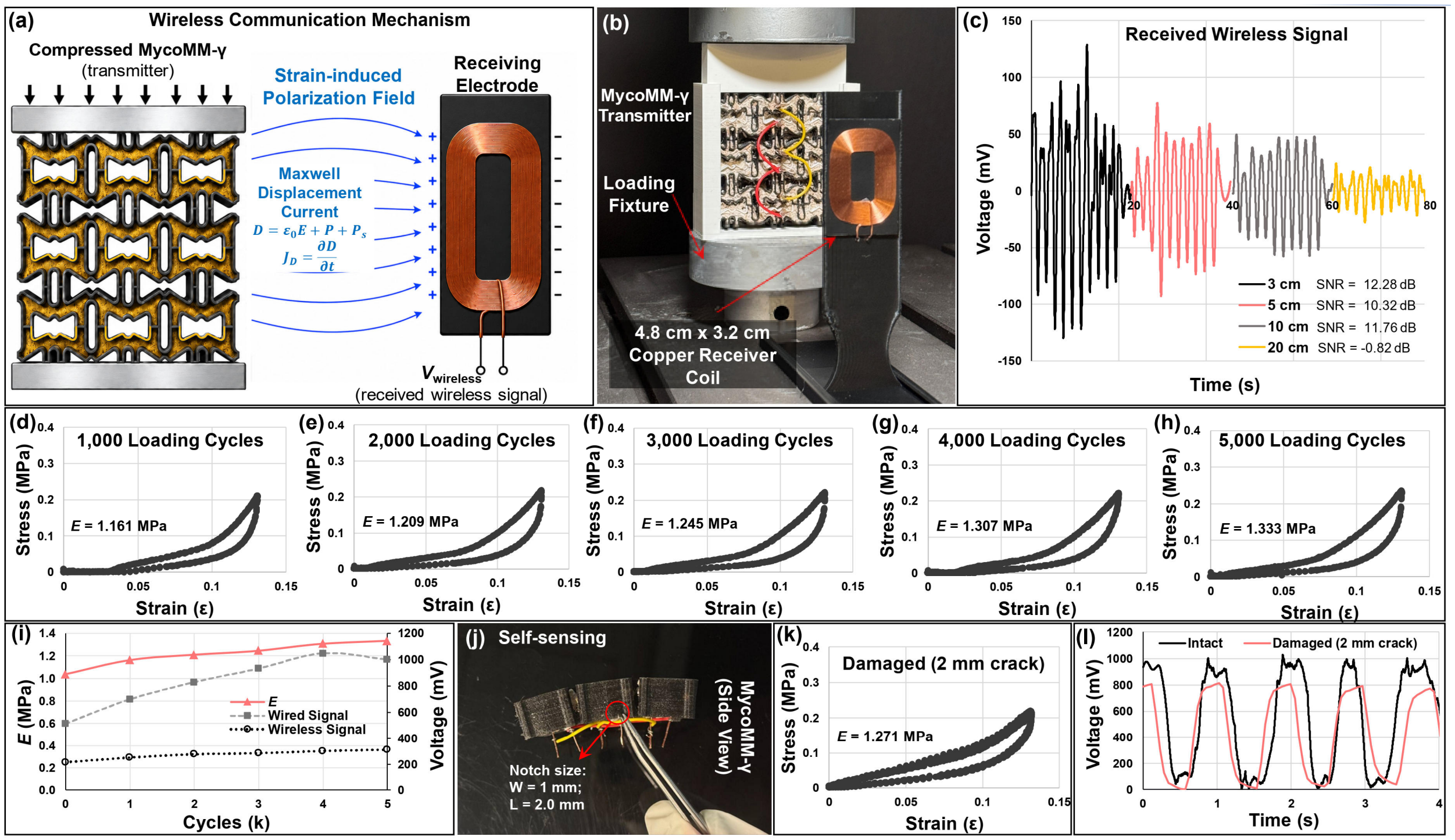

**Fig. 5 | Wireless readout, fatigue response, and self-powered damage sensing of MycoMM-γ. (a)** Schematic of the wireless sensing mechanism, in which cyclic deformation of the living TENG lattice generates a time-varying polarization field and Maxwell displacement current that are detected by a nearby receiving electrode. **(b)** Experimental configuration showing the compressed MycoMM-γ specimen, loading fixture, and 4.8.cm × 3.2 cm copper receiving electrode. **(c)** Representative wireless voltage signals measured at receiver distances of 3, 5, 10, and 20 cm, showing progressive attenuation with increasing separation. **(d–h)** Representative cyclic stress–strain responses after 1,000, 2,000, 3,000, 4,000, and 5,000 loading cycles, respectively, demonstrating continued cyclic stiffening without evidence of mechanical degradation. **(i)** Evolution of effective lattice modulus and wired and wireless voltage during fatigue loading, showing coupled increases in mechanical stiffness and electromechanical

output. **(j)** MycoMM-γ specimen after introduction of a controlled 2 mm side-wall notch used for structural health monitoring. **(k)** Comparison of the cyclic stress–strain responses before and after damage, showing a reduction in effective modulus from 1.333 to 1.271 MPa. **(l)** Comparison of the intact and damaged voltage responses, showing a decrease from 1001 to 814 mV and demonstrating greater electrical sensitivity to localized damage than the corresponding global stiffness change.

In contrast, the recovered wireless voltage decreased systematically as the separation distance increased, as shown in Fig. 5c. At 3 cm, the wireless peak-to-peak voltage was approximately 214 mV, corresponding to a reduction of about 58% relative to the simultaneously measured wired signal. At 5 cm, the recovered voltage decreased to approximately 134 mV, corresponding to a reduction of about 74%. At 10 cm, the wireless output was approximately 101 mV, corresponding to an 80% reduction. At 20 cm, the recovered voltage decreased to approximately 38 mV, representing a reduction of about 93%. This monotonic attenuation is consistent with weakening capacitive coupling and reduced detection of the polarization field as the receiver is moved farther from the lattice. The signal-to-noise (SNR) ratio further defined the practical range of the present proof-of-concept configuration. The recovered wireless response remained above the residual noise level at 3, 5, and 10 cm, with SNR values of 12.28, 10.32, and 11.76 dB, respectively. These values indicate that the deformation-synchronized component remained distinguishable after signal processing. At 20 cm, however, the SNR decreased to -0.82 dB, indicating that the recovered component was slightly weaker than the residual noise background. Although a periodic mechanically synchronized pattern remained visually identifiable at this distance, the 20 cm response should therefore be interpreted as noise-limited rather than as a reliable quantitative voltage measurement. The wireless signal was not expected to reproduce the magnitude of the wired voltage. The wired measurement directly sampled the source output, whereas the remote measurement depended on field coupling between the living TENG and the receiving electrode. Distance-dependent attenuation, imperfect capacitive coupling, receiver alignment, electrode geometry, environmental electrical pickup, and parasitic capacitance therefore reduced the recovered amplitude [35]. The central finding is that MycoMM-γ generated a deformation-synchronized remote signal that remained below the wired response and decreased systematically with distance, as expected for field-mediated wireless readout. These results establish proof-of-concept self-powered wireless sensing in an ELMM, in which deformation-generated electrical signals are detected remotely without an onboard power supply or conventional radio-frequency transmitter. The current implementation remains limited by weak long-range coupling and sensitivity to periodic artifacts, motivating improvements in shielding, grounding, receiver geometry, electrode alignment, environmental isolation, and calibration. Despite these limitations, Figs. 5a–c show that a living mechanical metamaterial can remotely convey its deformation-dependent electrical state through Maxwell displacement-current-mediated coupling.

### Fatigue analysis and electromechanical signal evolution in ELMMs

After the Day 30 growth measurements, the MycoMM-γ lattice was subjected to 5,000 cycles of displacement-controlled fatigue loading at 1 Hz. The test was limited to this number of cycles because the same specimen was preserved for a subsequent self-powered sensing experiment based on voltage changes. The fatigue study results are presented in Figs. 5d-h. Under cyclic loading, the elastic modulus increased from 1.037 MPa at the start of fatigue to 1.333 MPa after 5,000 cycles, corresponding to a cumulative increase of 28.5%. The largest stiffness change occurred during the first 1,000 cycles, where the modulus increased by 12.0%, followed by smaller incremental increases of 4.1%, 3.0%, 4.9%, and 2.0% over the next 1,000-cycle intervals. This trend suggests cyclic conditioning rather than damage accumulation. Under displacement-controlled loading, repeated deformation likely consolidated the fungal network, increased contact between the mycelium and TPU walls, reduced local micro-slip, and improved load transfer across hyphal bridges and lattice apertures. Beyond the first 1,000 cycles, the modulus evolution became more gradual, indicating that most of the rapid mechanical settling and contact stabilization occurred early in the fatigue process. The electrical response followed the same general trend as the mechanical stiffening. As seen in Fig. 5i, the wired voltage increased from 512 mV at the start of fatigue to 1001 mV after 5,000 cycles, corresponding to a cumulative increase of 95.5%. The wired signal peaked at 1048 mV after 4,000 cycles, corresponding to a 104.7% increase relative to the initial value, before showing a slight decrease of about 4% between 4,000 and 5,000 cycles. This behavior is consistent with the stiffness evolution of the lattice. As the specimen stiffened during cyclic conditioning, the same imposed displacement likely generated higher contact forces, more stable contact-separation interactions, and improved mechanical coupling between the mycelium and the TPU framework. These effects can increase triboelectric charge generation and the resulting displacement-current-driven voltage output. However, after several thousand cycles, the contact interfaces appear to approach a conditioned state, where further increases in stiffness and voltage become limited. The small voltage decrease after 4,000 cycles may reflect local rearrangement of contact interfaces, partial saturation of the effective triboelectric contact area, or minor changes in surface charge retention after repeated cycling, rather than mechanical degradation.

In addition, the wireless voltage was measured using a receiving electrode placed 3 cm away from the lattice. As seen in Fig, 5i, the wireless voltage increased from 214 mV to 311 mV, corresponding to a cumulative increase of 45.3%. Although the wireless signal was lower than the wired signal at all cycle levels, it tracked the same fatigue-induced evolution. This confirms that mechanically induced electrical changes in the living lattice can be detected without direct wiring, although the wireless response is naturally attenuated by capacitive coupling, propagation distance, and environmental noise. Overall, the fatigue results show that the MycoMM-γ lattice underwent cyclic stiffening rather than degradation over the applied cycles. The coupled increase in stiffness and voltage suggests that voltage evolution can serve as an electromechanical indicator of cyclic conditioning and stiffness development. After 5,000 cycles, both the mechanical and electrical responses showed no major additional change, indicating that the lattice had largely stabilized under the applied displacement-controlled loading. These findings support the use of wired and wireless voltage monitoring as a potential sensing strategy for tracking stiffness evolution, cyclic conditioning, and future damage accumulation in living metamaterial systems.

### Self-powered structural health monitoring with ELMMs

After fatigue conditioning, the same MycoMM-γ specimen was used to evaluate self-powered structural health monitoring functionality through changes in the voltage signature. For this test, a controlled 2 mm notch crack was introduced on the side walls of the unit cells in the middle row, as shown in Fig. 5j. The baseline mechanical and electrical responses were first recorded immediately before damage, and the same displacement-controlled loading condition was then repeated at 1 Hz after notching, as shown in Fig. 5k. $E$ decreased from 1.333 MPa to 1.271MPa, corresponding to a 4.7% reduction, confirming that the side-wall notch locally disrupted load transfer and increased lattice compliance. The voltage response showed a stronger relative change, decreasing from 1001 mV to 814 mV, corresponding to an 18.7% reduction, as shown in Fig. 5k. This larger electrical sensitivity indicates that the voltage output is not only governed by global stiffness, but also by local contact-separation kinematics, contact pressure, interfacial charge transfer, and signal collection through the fungal/electrode network. In the present configuration, the notch reduced the mechanically effective contact evolution in the damaged row, resulting in a clear decrease in voltage amplitude relative to the intact baseline. This result demonstrates that MycoMM-γ can potentially function as a self-powered sensing material, where damage is detected through deviations in the electromechanical signal rather than through an externally attached sensor. Because the lattice itself is the transducer, structural defects alter the same deformation pathways that generate the TENG signal. The side-wall notch locally interrupted load-bearing ligaments, redistributed strain within the bow-tie architecture, and modified the contact conditions between the TPU and PLA triboelectric regions.

As a final biological control, we prepared a nonviable-fungal MycoMM-γ specimen to assess whether the measured voltage could be attributed to fungal bioelectrical activity alone. The fungal inoculum was rendered nonviable by thermal treatment at 75 °C for 90 min and introduced into the lattice grooves using the same procedure as for the living specimens. Under the same cyclic excitation, the heat-killed control produced only low-level noise and unstable artifacts, with no reproducible deformation-synchronous voltage response comparable to that of the living MycoMM-γ lattice. The corresponding signal is provided in the Supplementary Materials. However, heat inactivation alters fungal continuity, hydration, interfacial adhesion, and electrical transport and therefore does not reproduce the mature living biointerface. Accordingly, this control is interpreted as supporting evidence rather than as an isolated proof of the electromechanical mechanism. Independent validation using the nonliving silicone–carbon nanotube configuration confirmed that cyclic TPU–PLA contact and separation can generate a deformation-synchronous triboelectric output without fungal activity. Taken together with the force–voltage relationship, load-dependent power maximum, damage-induced voltage shift, and silicone–carbon nanotube control, the results support a TENG-dominant mechanism in which the TPU–PLA pair generates triboelectric charge, while the intact hydrated fungal network enhances charge collection, interfacial coupling, and mechanical integration rather than acting as an independent bioelectrical power source.

## Discussion

This study introduces ELMMs in which an architected polymer lattice and a viable fungal phase function as coupled structural and electromechanical components. The lattice defines deformation pathways, growth regions, contact interfaces, and signal-collection routes, while the fungal phase introduces post-fabrication evolution through growth, consolidation, dormancy, reactivation, and regrowth. A major finding is the inverse-Ashby adaptive trajectory, in which effective modulus increases while effective density decreases during colonization. Across the three architectures, modulus increased by 7.7–20.0%, while density decreased by 11.0–16.1%. The corresponding endpoint inverse-Ashby coefficients were 0.51, 0.81, and 1.54 for MycoMM-α, MycoMM-β, and MycoMM-γ, respectively. These values describe the stiffness–density trajectory over the tested growth interval and should not be interpreted as universal material constants. The simultaneous mass reduction and stiffening likely arise from distinct but coupled processes. Fungal metabolism consumes nutrient and lignocellulosic substrate and releases carbon dioxide, water, and volatile products, permitting net mass loss. At the same time, hyphal extension, aperture bridging, wall adhesion, extracellular matrix formation, and fungal–polymer interfacial consolidation improve structural connectivity and load transfer. The moisture-matched, heat-killed MycoMM-α control supports this interpretation: the nonliving lattice showed only a 1.1% modulus increase and minimal density reduction, compared with a 7.7% modulus increase and 13.6% density reduction in the living specimen. However, this control does not fully separate metabolic carbon loss from moisture transport or microstructural rearrangement, which will require direct dry-mass, respiration, and moisture-sorption measurements.

Differences among the three $k_{\mathrm{inv}}$ values also indicate that visible fungal coverage alone does not determine mechanical adaptation. MycoMM-α exhibited greater final coverage than MycoMM-β but a smaller stiffness gain. This may reflect differences in how fungal growth overlaps with mechanically active regions, although this remains a hypothesis because only a limited number of architectures were evaluated and local growth–deformation overlap was not directly measured. The fungal network also enabled partial mechanical recovery after damage. Localized node removal reduced modulus by 22.0%, after which 15 days of regrowth recovered 71.5% of the lost stiffness. Cutting a primary ligament caused a 28.9% reduction and 51.8% recovery. The lower recovery after ligament cutting is expected because fungal regrowth can bridge cavities but cannot fully replace a severed TPU load-bearing member. Dormancy provided an additional temporal function: withholding moisture and nutrients for 30 days changed modulus by only 0.6%, while rehydration and feeding produced an 8.9% increase. These results demonstrate short-term dormancy and reactivation, but not yet long-term storage stability. MycoMM-γ extended these behaviors into triboelectric energy harvesting and self-sensing. During colonization, modulus increased by 20.0%, while voltage increased from approximately 10 to 428 mV. The load-dependent power maximum near 20 MΩ and monotonic force–voltage response support a TENG-dominant mechanism. The reduced V–Q–x theoretical model captured the main voltage envelope but underestimated the peak because it assumes an average gap, nominally identical unit cells, simplified series–parallel behavior, and spatially uniform activation. It should therefore be interpreted as a first-order physics-guided model. The hydrated fungal phase is best viewed as a moisture-dependent conductive and interfacial pathway rather than the source of triboelectric charge. This interpretation is supported collectively by the silicone–carbon nanotube control, heat-killed fungal control, deformation synchronization, force–voltage correlation, load matching, and damage-induced voltage shift. Wireless readout occurred through field-mediated capacitive coupling rather than conventional radio-frequency telemetry. Signals remained distinguishable above noise at 3, 5, and 10 cm, whereas the 20 cm response was noise-limited. The low-cycle fatigue experiment further showed cyclic conditioning rather than established fatigue resistance, with increases in modulus and wired and wireless voltage.

Overall, these results show that architected geometry can direct a living phase toward mechanically and electrically consequential regions while preserving growth, repair, dormancy, reactivation, and signal transmission. The resulting systems extend beyond a passive lattice containing a biological filler: architecture translates fungal activity into adaptive stiffness, partial mechanical recovery, triboelectric energy conversion, self-sensing, and remotely detectable state information. This work therefore establishes a foundation for living material systems whose mechanical and sensing functions continue to evolve after fabrication. Several limitations should nevertheless be recognized. This proof-of-concept study uses one continuously monitored biological specimen for each architecture (n=1 per geometry), allowing time-dependent mechanical and electromechanical evolution to be examined within the same living system. The observed trajectories demonstrate mechanistic feasibility across distinct architectures, including inverse-Ashby adaptive stiffening, self-healing, and deformation-dependent electrical output, but they do not establish population-level reproducibility or quantify specimen-to-specimen variability. Future studies should therefore include independent biological replicates to evaluate statistical robustness and the variability associated with fungal growth and colonization. Additional architectures are also needed to establish general design rules. Direct viability and biomass measurements, longer cyclic-loading experiments, and extended dormancy–reactivation studies will further clarify the biological and mechanical mechanisms. Wireless measurements will require standardized signal-processing procedures, independent receiver validation, and stronger environmental controls. Finally, the analytical and numerical models rely on homogenized material properties and simplified interface and boundary assumptions, and therefore do not capture the full spatial, temporal, and nonlinear complexity of the evolving living network.

# Materials and Methods

## Fabrication

The three-dimensional models of MycoMM-α and MycoMM-β were selected from a larger design population generated using an in-house generative design framework. The selected RUCs were reconstructed in SolidWorks, assembled into 3 × 3 planar arrays and exported as stereolithography files. The files were imported into Ultimaker Cura and fabricated by fused deposition modelling using an Ultimaker S3. Each lattice measured approximately 76.2 mm × 76.7 mm × 16.0 mm and contained nine RUCs. Shallow grooves were integrated along selected lattice walls to guide fungal placement and growth through mechanically active regions. Perimeter ports provided access for inoculation, hydration and nutrient delivery. MycoMM-α and MycoMM-β were printed from thermoplastic polyurethane, TPU (industrial-grade TPU 95A, UltiMaker B.V.), using a 0.4 mm nozzle, a nozzle temperature of 225 °C, a build-plate temperature of 60 °C, a layer height of 0.15 mm, a nominal line width of 0.40 mm, and a printing speed of 25 mm $s^{-1}$. The infill fraction was 100%. Printing orientation and toolpath settings were maintained across specimens to reduce manufacturing variability. Support material was removed after fabrication, and the groove network was inspected for blockage, incomplete deposition, or other printing defects. Empty TPU lattices of each architecture were mechanically tested before fungal integration to establish the baseline response of the printed framework. The corresponding stress–strain curves are provided in the Supplementary Information. MycoMM-γ was derived from the MycoMM-β bow-tie architecture by integrating PLA (commercial premium-grade, UltiMaker B.V.), within selected central contact regions of each unit cell. The TPU framework served as the relatively tribo-positive structural phase, while PLA served as the relatively tribo-negative contact phase. PLA was selected for its printability and mechanical compatibility with the TPU framework rather than for maximum triboelectric output. MycoMM-γ was fabricated in a single dual-material printing process using the UltiMaker S3 equipped with two 0.4 mm print cores. The TPU and PLA regions were printed concurrently from the same digital model, with automatic material switching used to place PLA selectively within the designated contact regions. TPU was printed at 225 °C and PLA at 200 °C, using a common build-plate temperature of 60 °C, a layer height of 0.15 mm, and a nominal line width of 0.40 mm. Material-specific printing speeds were controlled through the Cura dual-extrusion profile. The final lattice contained three mechanically active rows, each comprising three-unit cell TENG regions.

A commercially available dehydrated mycelium material supplied by Grow.bio, Ecovative Design LLC, USA, was used as the living phase. The material consisted of *Ganoderma lucidum mycelium* precolonized on a lignocellulosic hemp-hurd substrate. Under aseptic conditions, the dehydrated material was reactivated using approximately 171.6 wt% sterile DI water and 4.9 wt% flour-based nutrient supplement, relative to the mass of the dehydrated material, as recommended by the manufacturer. The flour served as an additional carbohydrate-rich nutrient source during reactivation and subsequent colonization. The mixture was homogenized until a moldable inoculum was obtained. After 5 days of colonization, the reactivated inoculum was transferred into the lattice grooves using sterile tweezers and gently compacted to establish continuous contact with the TPU walls while maintaining the open unit cell apertures. To maintain a high-humidity microenvironment, all inoculated lattices were enclosed in sealed polyethylene bags before being placed into a temperature- and humidity-controlled Mushroom Eco Box growth chamber. Incubation was conducted at an ambient 23 °C and 70% relative humidity. Each specimen was temporarily unsealed and misted with 1 mL of sterile water at 12:00 pm each day to maintain local high humidity (>85% RH) within the enclosure. Specimens were removed only for scheduled imaging and testing, and they were returned to their sealed bags and the growth chamber immediately afterward. For the moisture-matched nonliving control, the fungal inoculum was heat-treated at 75 °C for 90 min before groove loading. The material was cooled to room temperature under sterile conditions, introduced using the exact same packing procedure, and maintained under the identical bagging, incubation, watering, and testing schedule as the living MycoMM-α specimen.

Copper pins were inserted into the fungi-filled grooves of MycoMM-γ to provide electrical access to the hydrated fungal regions. The three unit-cell regions within each row were electrically connected as parallel subunits, while the three rows were connected in series so that their row-level voltage contributions were additive. All pin connections and external wires were secured to the rear of the lattice to minimize relative movement during testing. Before introducing the fungal phase, the groove network of a separate MycoMM-γ specimen was filled with a silicone composite (Silicone Rubber 15A, DecorRom) mixed with 1 wt% industrial grade multi-walled carbon nanotubes powder (XFQ041, XF Nano, Inc). This nonliving conductive configuration was mechanically cycled to confirm that the TPU-PLA architecture generated a deformation-synchronized triboelectric response independently of spontaneous fungal electrical activity. Images and electrical results for this control are provided in the Supplementary Information. Remote signals were detected using a 48.0 mm × 32.0 mm × 1.0 mm wireless charging receiver coil, IWAS4832AEEB120KF1, Vishay Dale. The receiver was mounted on a fixed PLA stand with its active surface facing the lattice. Receiver position and orientation were maintained during each distance-dependent measurement.

## Experiments

Mechanical tests were performed using an Instron 8874 biaxial servo-hydraulic testing system. The lattice was positioned within a custom fixture consisting of a rear support plate and a transparent polymethyl methacrylate (PMMA) front plate. This configuration limited out-of-plane wrinkling or buckling while preserving optical access to the fungal network and damaged regions. Compression was applied uniformly across the upper surface of the specimen. Tests were performed under a 5 mm displacement-controlled amplitude at 0.5 and 1 Hz. $E$ was determined from a linear fit to the nominal stress–strain response using a procedure adapted from ISO 13314:2011 [29]. $k$ was evaluated using a procedure adapted from ISO 7743:2017 [36]. The force at 25% nominal compressive strain was extracted from the force–displacement response. The corresponding $k$ was calculated by dividing this force by the displacement corresponding to 25% compression of the initial specimen height. The same procedure was applied to all specimens and time points. Voltage was recorded using an NI 9220 data-acquisition module with an input impedance of 1 GΩ. Voltage signals were acquired synchronously in LabVIEW. Open-circuit voltage and short-circuit current were recorded for ten cycles at 0.5 and 1 Hz on Days 1, 5, 10, 20 and 30. For load-dependent measurements, external resistances from 10 MΩ to 1 GΩ were connected across the TENG output. The peak-to-peak voltage was extracted at each resistance. The MycoMM-$\gamma$ lattice was supplied with water and nutrient and allowed to rest for one day before remote testing. A 5 mm displacement amplitude was applied at 0.5 Hz. Wired and remote voltage responses were recorded simultaneously with the receiver positioned at 3, 5, 10 and 20 cm from the lattice. Receiver orientation and height were held constant. The wireless traces contained periodic electrical artifacts that partially obscured the deformation-synchronized TENG response. To recover the mechanical component, the signals were grouped by artifact phase, filtered around the 0.5 Hz excitation band, and recombined based on synchronization with the wired reference. The reported wireless peak-to-peak voltages represent the recovered mechanically synchronized signal. The SNR was calculated as $20\log_{10}\left(\mathrm{V}_{\mathrm{RMS,signal}}/\mathrm{V}_{\mathrm{RMS,noise}}\right)$, where the noise was the residual signal after filtering.

## Analytical modeling of the mechanical response

A reduced-order analytical model was developed to estimate the growth-dependent compressive stiffness of MycoMM-β. The model was restricted to MycoMM-β because its repeating bow-tie architecture can be decomposed into identifiable L-shaped and horizontal beam-like load paths. The architecture was represented using two constituent configurations, illustrated in Supplementary Fig. S2. Model I represents an L-shaped frame consisting of a vertical member of height $H$ connected to a horizontal member of length $L$. The lower end of the vertical member is fixed, while the terminal end of the horizontal member is guided such that horizontal translation and cross-sectional rotation are restricted while vertical translation remains permitted under the applied force $F$. Model II represents a horizontal fixed-guided beam of length $L$subjected to the same vertical loading condition. The structural members were modeled as prismatic Timoshenko beams to account for both bending and shear deformation. The growth-dependent effective flexural and shear rigidities were defined as:

$$\mathcal{B}(t) = E_{\mathrm{eff}}(t)I \tag{11}$$

$$\mathcal{S}(t) = G_{\mathrm{eff}}(t)A_s \tag{12}$$

where $I$ is the second moment of area and $A_s = \kappa A$ is the effective shear area. Here, $A$is the member cross-sectional area and $\kappa$is the shear-correction factor. As a first-order homogenization, the effective elastic modulus of the TPU–fungal composite member was calculated using an iso-strain rule of mixtures:

$$E_{\mathrm{eff}}(t) = v_{\mathrm{T\ U}}E_{\mathrm{T\ U}} + v_{\mathrm{f}}E_{\mathrm{f}}(t) \tag{13}$$

where $E_{\mathrm{T\ U}}$is the elastic modulus of the TPU framework, $E_{\mathrm{f}}(t)$ is the growth-dependent effective compressive modulus of the fungal composite phase, and $v_{\mathrm{T\ U}}$ and $v_{\mathrm{f}}$ are their corresponding effective volume fractions, satisfying the following equation:

$$v_{\mathrm{T\ U}} + v_{\mathrm{f}} = 1 \tag{14}$$

The values of $E_{\mathrm{f}}(t)$ were obtained independently from compression tests of cubic fungal-composite specimens at the same growth stages examined for MycoMM-β. The cubic specimens and their growth-day-resolved stress–strain curves over the 30-day period are presented in Supplementary Fig. S1. The experimentally measured modulus at each growth day was used directly in the corresponding analytical calculation. Thus, $E_{\mathrm{f}}(t)$ represents the effective modulus of the colonized mycelium–lignocellulosic composite rather than the intrinsic modulus of isolated fungal hyphae.

*Model I: L-shaped frame:* Model I is statically indeterminate because the guided terminal at node $C$ introduces a redundant horizontal reaction $R_C$ and a redundant terminal moment $M_C$. The internal bending moment along the horizontal member is:

$$M_h(s) = M_C - F \ \ , 0 \leq s \leq L \tag{15}$$

where $s$ is measured from node $C$ toward corner $B$. The bending moment along the vertical member is:

$$M_v(y) = M_C - FL + R_C y, 0 \leq y \leq H \tag{16}$$

where $y$ is measured from corner $B$ toward the fixed support at node $A$. The zero-rotation condition at the guided terminal is expressed as:

$$0 = \frac{\partial \ \ _{b,I}}{\partial \ \ _{C}} = \frac{1}{\mathcal{B}(t)} \left[ \int_0^L (M_C - F \ \ ) \ d \ \ + \int_0^H (M_C - FL + R_C y) \ d \ \ \right] \tag{17}$$

The zero-horizontal-displacement condition is:

$$0 = \frac{\partial \ \ _{b,I}}{\partial R_C} = \frac{1}{\mathcal{B}(t)} \int_0^H (M_C - FL + R_C y) \, y \, d \tag{18}$$

Simultaneous solution of these compatibility equations gives:

$$R_C = \frac{3 \ \ L^2}{H(H+4L)} \tag{19}$$

and

$$M_C = \frac{F \ \ (H+2L)}{H+4L} \tag{20}$$

The bending strain energy of Model I is:

$$U_{b,I} = \int_0^L \frac{M_h^2(s)}{2\mathcal{B}(t)} \ d \ \ + \int_0^H \frac{M_v^2(y)}{2\mathcal{B}(t)} \ d \tag{21}$$

Application of Castigliano’s second theorem gives the bending contribution to the vertical displacement:

$$\delta_{b,I} = \frac{\partial \ \ _{b,I}}{\partial} = \frac{F \ \ ^3(H+L)}{3\mathcal{B}(t)(H+4L)} \tag{22}$$

The shear forces in the horizontal and vertical members are $F$ and $R_C$, respectively. The resulting shear displacement is:

$$\delta_{s,I} = \frac{\partial \ \ _{s,I}}{\partial} = \frac{F}{\mathcal{S}(t)} \left[ 1 + \frac{9L^3}{H(H+4L)^2} \right] \tag{23}$$

The total Model-I displacement is:

$$\delta_I = \delta_{b,I} + \delta_{s,I} \tag{24}$$

and its equivalent stiffness is therefore:

$$K_I(t) = \frac{F}{\delta_I} = \left[ \frac{L^3(H+L)}{3\mathcal{B}(t)(H+4L)} + \frac{L}{\mathcal{S}(t)} \left( 1 + \frac{9L^3}{H(H+4L)^2} \right) \right]^{-1} \tag{25}$$

*Model II: guided horizontal beam:* Model II consists of a horizontal beam of length $L$, fixed at node $A$ and guided at node $C$. The guided terminal prevents cross-sectional rotation while permitting vertical translation under the applied force $F$. The terminal reaction moment is:

$$M_C = \frac{F}{2} \tag{26}$$

Taking $x = 0$ at the guided terminal, the internal bending moment and shear force are:

$$M(x) = \frac{F}{2} - F \tag{27}$$

and

$$V(x) = F \tag{28}$$

The bending strain energy is:

$$U_{b,II} = \int_0^L \frac{M^2(x)}{2\mathcal{B}(t)} \, d \tag{29}$$

which gives

$$\delta_{b,II} = \frac{\partial \;\; _{b,II}}{\partial} = \frac{F \;\; ^3}{12\mathcal{B}(t)} \tag{30}$$

Giving

$$\delta_{s,II} = \frac{\partial \;\; _{s,II}}{\partial} = \frac{F}{\mathcal{S}(t)} \tag{31}$$

The total displacement is:

$$\delta_{II} = \delta_{b,II} + \delta_{s,II} \tag{32}$$

and the corresponding equivalent stiffness is:

$$K_{II}(t) = \frac{F}{\delta_{II}} = \left[\frac{L^3}{12\mathcal{B}(t)} + \frac{L}{\mathcal{S}(t)}\right]^{-1} \tag{33}$$

*Architecture-level stiffness:* Within the representative decomposition of MycoMM-β, each structural row contains one Model-I contribution and two Model-II contributions acting as parallel load paths. The three repeating rows along the loading direction are treated as approximately equivalent configurations connected in series. The architecture-level theoretical stiffness is therefore calculated as:

$$k_\beta^{\text{th}}(t) = \eta_\beta \frac{K_I(t) + 2K_{II}(t)}{3} \tag{34}$$

where $\eta_\beta$ is a geometry-dependent kinematic correction factor. A value of $\eta_\beta = 1$ used for present architecture, corresponding to the first-order assumption that the deformation of each row is approximately one-third of the global axial displacement. This value is specific to the geometry and loading configuration examined here and should not be interpreted as a universal parameter. For other lattice architectures, $\eta_\beta$ should be determined from the number and connectivity of active rows, their relative deformation, or calibration against finite-element or experimental results. The same geometric parameters, phase fractions, and kinematic assumptions were retained at all growth stages. Only the independently measured fungal-composite modulus $E_{\text{f}}(t)$ was updated according to the corresponding cubic-specimen measurement. The resulting theoretical stiffness trends were compared with the experimental responses in Fig. 3k–o.

The analytical formulation assumes small deformation, linear elastic and isotropic material behavior, prismatic members, perfect interfacial bonding, spatially uniform fungal reinforcement, and ideal fixed and guided boundary conditions. It does not explicitly account for large member rotation, progressive aperture closure, self-contact, local buckling, joint compliance, TPU viscoelasticity, moisture-dependent behavior, or spatial heterogeneity of fungal colonization. Axial deformation is also neglected in the present bending-dominated formulation. Because the experimental stiffness is obtained from a finite-strain compression response, the analytical results are interpreted as a first-order prediction of the stiffness magnitude and growth-dependent trend rather than a complete description of the nonlinear response.

## Gap-based modeling of the electrical response

The biohybrid lattice MycoMM-γ was represented as a distributed TENG array with series and parallel electrical connections. The device consists of three mechanically active rows, each containing three-unit cell TENGs. Because the fungi-filled electrode regions within each row are electrically interconnected, the three unit cells in a given row were modeled as parallel subunits. The three rows were then connected in series through the external wiring, such that their row-level voltage outputs were additive. For nominally identical unit cells, the threefold increase in capacitance produced by the parallel connection within each row is approximately offset by the threefold reduction in capacitance resulting from the series connection of the rows. Therefore, the equivalent capacitance of the full lattice can be approximated as:

$$C_{\text{e}}\;\,(t) \approx C_{\text{c ll}}(t) \tag{35}$$

The global displacement was prescribed as:

$$u(t) = \frac{u_{\mathrm{max}}}{2}[1 - \cos(2\pi f(t - \tau))] \tag{36}$$

where $u_{\mathrm{ma}}$ $= 5$ mm is the maximum axial displacement, $f = 0.5$ Hz is the loading frequency, and $\tau$ is a phase-shift parameter used to synchronize the prescribed displacement with the measured voltage response. The V-Q-x displacement variable was defined as the local TPU-PLA gap rather than the global displacement. Because the lattice contains three rows along the loading direction, the global displacement was distributed across the rows. The average local gap was estimated as:

$$\bar{g}(t) = g_0 - \eta_g \frac{u(t)}{3} \tag{37}$$

where $g_0$ is the initial average gap between the layers, taken as approximately 1.8 mm based on the groove geometry of the lattice, and $\eta_g$ is the effective gap-transfer factor. While the proposed simplified model represents the unit cell TENG using an average gap variable, the actual deformation of the bow-tie unit cell in MycoMM-γ is nonuniform. The central TPU-PLA region approaches near closure during compression, whereas the side regions remain partially open. Because triboelectric output is highly sensitive to local contact, separation distance, and contact pressure, the central region may contribute disproportionately to the measured voltage. As a result, the average-gap approximation can underestimate the peak voltage response by smoothing out localized high-activation regions, which likely contributes to the remaining discrepancy between the V-Q-x prediction and the experimental voltage peaks shown in Fig. 4o. In this first-order model, $\eta_g = 1.0$ was used, corresponding to the assumption that the row-level deformation is approximately one-third of the global axial displacement. This value is specific to the present symmetric three-row geometry and should not be interpreted as a universal constant. For other lattice architectures, the gap-transfer factor can be defined as $\eta_g = \Delta\bar{g}/u_{\mathrm{ro}}$ , where $\Delta\bar{g}$ is the average local gap closure of the opposing triboelectric surfaces and $u_{\mathrm{ro}}$ is the corresponding row-level displacement. The value of $\eta_g$ can be determined from geometric kinematics, finite-element simulations, or image-based measurements of local gap evolution. For architectures exhibiting strongly nonlinear deformation, the gap-transfer factor may instead be expressed as a displacement-dependent function, $\eta_g = \eta_g(u)$. However, the instantaneous gap closure was defined as:

$$\delta(t) = g_0 - \bar{g}(t) \tag{38}$$

The effective electromechanical activation of the fungi-polymer interface was described using the following smooth Hill-type contact-growth function:

$$\alpha(t) = \frac{(\delta(t)/\delta_c)^\beta}{1+(\delta(t)/\delta_c)^\beta} \tag{39}$$

where $\alpha(t)$ is the normalized activation factor, $\delta_c$ is the characteristic gap closure required for interfacial activation, and $\beta$ controls the sharpness of the contact-growth response. A cubic exponent, $\beta = 3.0$ was selected to represent nonlinear contact evolution in the curved TPU-PLA gap, where the active interfacial region is expected to grow slowly at small closure and more rapidly as the curved surfaces approach each other. The characteristic gap closure, $\delta_c$, was assumed to be approximately 0.7 mm, representing an intermediate closure within the available TPU-PLA gap where significant fungi-polymer interfacial activation is expected to occur. The full V-Q-x relation for the loaded voltage measured by the data-acquisition system is [37]:

$$V_R(t) = V_{\mathrm{o\ ,e}}(t) - \frac{Q(t)}{C_{\mathrm{e}}(t)} \tag{40}$$

where $V_{\mathrm{R}}(t)$ is the voltage measured across the data acquisition input resistance ($R$), $V_{\mathrm{o\ ,e}}(t)$ is the equivalent open-circuit source voltage of the series-connected lattice, $Q(t)$ is the transferred charge, and $C_{\mathrm{e}}(t)$ is the deformation-dependent equivalent capacitance. The charge-transfer dynamics are governed by the following equation:

$$\frac{d\ \ (t)}{dt} = \frac{V_{\mathrm{R}}(t)}{R} \tag{41}$$

where $R \approx 1$ GΩ for the used data acquisition system. Thus, the measured voltage is a high-impedance loaded voltage rather than an ideal open-circuit voltage. Owing to the high input impedance of the measurement system, the measured voltage closely approximates the open-circuit response. Accordingly, the voltage prediction was implemented using the following high-impedance loaded-voltage approximation:

$$V_R(t) = V_{\text{base},0} + b_1(t - t_{\text{start}}) + V_{\text{amp}}\alpha(t) \tag{42}$$

where $V_{\text{base},0}$ is the baseline voltage at the beginning of the fitting window, $b_1$ accounts for slow baseline drift, $t_{\text{start}}$ is the first time point of the analyzed window, and $V_{\text{amp}}$ is the fitted equivalent voltage amplitude of the complete series-connected lattice. The voltage-scale and baseline terms were not treated as independent material constants. Instead, they were used as measurement-level normalization parameters to map the normalized electromechanical activation function, $\alpha(t)$, to the high-impedance voltage measured by the data acquisition system. Specifically, $V_{\text{amp}} \approx 0.40$ V represents the effective sub-volt voltage scale of the complete biohybrid lattice. $V_{\text{base},0} \approx 20$ mV and $b_1 \approx -1.1$ mV/s account for the initial voltage offset and slow baseline drift associated with high-impedance TENG measurements, where the measured response can be influenced by finite input impedance, charge leakage, humidity, surface roughness, and contact-force-dependent interfacial activation [37,38]. These parameters do not control the predicted waveform shape, which is governed by the gap-closure relation and the smooth contact-activation function. A geometric capacitance estimate was also calculated to preserve the physical interpretation of the V-Q-x framework:

$$C_{\text{e ,geom}}(t) = \frac{\varepsilon_0 A_{\text{c ll,proj}}}{\bar{g}(t) + t_{\text{TPU}}/\varepsilon_{\text{TPU}} + t_{\text{PLA}}/\varepsilon_{\text{PLA}}} \tag{43}$$

where $\varepsilon_0$ is the vacuum permittivity ($8.854 \times 10^{-12}$ F/m), $A_{\text{c ll,pro}}$ is the estimated projected active area of one unit cell, $t_{\text{T U}} = 0.5$ mm and $t_{\text{P A}} = 0.5$ mm are the TPU and PLA layer thicknesses, and $\varepsilon_{\text{T U}}$ and $\varepsilon_{\text{P A}}$ are their relative permittivities, taken as approximately 6.0 and 2.7, respectively. These values were used only for estimating the order of magnitude of the gap-dependent capacitance. The projected active area of one unit cell was estimated as $A_{\text{c ll,pro}} \approx (76.7/3) \times 16 = 409.1409.1$ $mm^2$. Here, 76.7 mm is the total lattice width, the division by 3 accounts for the three unit cells across the lattice, and 16 mm is the out-of-plane specimen depth. This value was used as a projected-area estimate for the geometric capacitance calculation. The actual active fungi-polymer interfacial area may differ because of the curved gap geometry and partial contact activation. The capacitance estimate was included to relate the gap-based kinematic model to the standard V-Q-x description. Although the gap-based V-Q-x model was developed primarily for the Day 30 specimen, where the TENG response was most stable and pronounced, the same framework can in principle be extended to other growth days because the lattice geometry, electrode layout, and loading configuration remain unchanged.

However, the voltage amplitude and signal stability depend strongly on the biological state of the fungi electrode network, including fungal continuity, moisture content, conductivity, interfacial contact quality, and charge-transfer efficiency. Therefore, day-dependent changes can be introduced through an experimentally determined normalization factor, factor, $S_d = V_d/V_{30}$, where $V_d$ is the baseline-corrected voltage at growth day (*d*), and Day 30 can be used as the reference condition. This factor should not be treated as a freely selected fitting parameter, but as a measured scaling factor obtained under the same loading condition.

## Supplementary Materials

The PDF file includes:
Supplementary Text
Figs. S1 to S3
Tables S1 to S3
Legends for Videos S1 to S3
Other Supplementary Material for this manuscript includes the following:
Videos S1 to S3

## Acknowledgments

**Funding:** A.H.A. acknowledges support from the National Science Foundation (NSF) under grant CMMI-2235494. **Author contributions:** Conceptualization: A.H.A..; Methodology: A.H.A.; Investigation: W.M., W.L., J.L., K.B., Y.M., P.J. and A.H.A.; Visualization: W.M., W.L., P.J. and A.H.A., Writing—original draft: A.H.A., W.M., K.B. and P.J.; Writing—review and editing: A.H.A. and P.J.; Supervision: A.H.A.; All authors analyzed and interpreted the data. Competing interests: The authors declare that they have no competing interests. Data and materials availability: All data needed to evaluate the conclusions in the paper are present in the paper and/or the Supplementary Materials. All geometries were created by the authors using CAD software. Figures were assembled and refined using standard illustration tools. Some of the selected elements in Figs. 1, 4 and 5 were visually enhanced using a generative rendering tool for presentation clarity, without modification to geometry, dimensions, or technical content.

# References

1. Merindol, R., & Walther, A. (2017). Materials learning from life: concepts for active, adaptive and autonomous molecular systems. Chemical Society Reviews, 46(18), 5588-5619.
2. Kaspar, C., Ravoo, B. J., van der Wiel, W. G., Wegner, S. V., & Pernice, W. H. (2021). The rise of intelligent matter. Nature, 594(7863), 345-355.
3. Nguyen, P. Q., Botyanszki, Z., Tay, P. K. R., & Joshi, N. S. (2014). Programmable biofilm-based materials from engineered curli nanofibres. Nature communications, 5(1), 4945.
4. Dos Santos, A. X. D. S., & Liberali, P. (2018). From single cells to tissue self-organization. The FEBS journal, 286(8), 1495.
5. Janmey, P. A., & McCulloch, C. A. (2007). Cell mechanics: integrating cell responses to mechanical stimuli. Annu. Rev. Biomed. Eng., 9(1), 1-34.
6. An, B., Wang, Y., Huang, Y., Wang, X., Liu, Y., Xun, D., ... & Zhong, C. (2022). Engineered living materials for sustainability. Chemical Reviews, 123(5), 2349-2419.
7. Rodrigo-Navarro, A., Sankaran, S., Dalby, M. J., Del Campo, A., & Salmeron-Sanchez, M. (2021). Engineered living biomaterials. Nature Reviews Materials, 6(12), 1175-1190.
8. Srubar, W. V. (2021). Engineered living materials: taxonomies and emerging trends. Trends in biotechnology, 39(6), 574-583.
9. Duraj-Thatte, A. M., Manjula-Basavanna, A., Rutledge, J., Xia, J., Hassan, S., Sourlis, A., ... & Joshi, N. S. (2021). Programmable microbial ink for 3D printing of living materials produced from genetically engineered protein nanofibers. Nature Communications, 12(1), 6600.
10. Heveran, C. M., Williams, S. L., Qiu, J., Artier, J., Hubler, M. H., Cook, S. M., ... & Srubar, W. V. (2020). Biomineralization and successive regeneration of engineered living building materials. Matter, 2(2), 481-494.
11. Xin, A., Su, Y., Feng, S., Yan, M., Yu, K., Feng, Z., ... & Wang, Q. (2021). Growing living composites with ordered microstructures and exceptional mechanical properties. Advanced Materials, 33(13), 2006946.
12. Ding, A., Gasvoda, K. L., Cleveland, D. S., Ayyagari, S., & Alsberg, E. (2025). Cell contractile force-mediated morphogenetic tissue engineering via 4D printed degradable hydrogel scaffolds. Advanced Science, 12(48), e07288.
13. Sharma, D., & Le Ferrand, H. (2025). 3D printed gyroid scaffolds enabling strong and thermally insulating mycelium-bound composites for greener infrastructures. Nature Communications, 16(1), 5775.
14. Ouyang, L., Armstrong, J. P., Salmeron-Sanchez, M., & Stevens, M. M. (2020). Assembling living building blocks to engineer complex tissues. Advanced Functional Materials, 30(26), 1909009.
15. Jiao, P., Mueller, J., Raney, J. R., Zheng, X., & Alavi, A. H. (2023). Mechanical metamaterials and beyond. Nature communications, 14(1), 6004.
16. Surjadi, J. U., Gao, L., Du, H., Li, X., Xiong, X., Fang, N. X., & Lu, Y. (2019). Mechanical metamaterials and their engineering applications. Advanced Engineering Materials, 21(3), 1800864.
17. Craster, R., Guenneau, S., Kadic, M., & Wegener, M. (2023). Mechanical metamaterials. Reports on Progress in Physics, 86(9), 094501.
18. Bertoldi, K., Vitelli, V., Christensen, J., & Van Hecke, M. (2017). Flexible mechanical metamaterials. Nature Reviews Materials, 2(11), 1-11.
19. Wang, H., Tao, J., Wu, Z., Weiland, K., Wang, Z., Masania, K., & Wang, B. (2024). Fabrication of living entangled network composites enabled by mycelium. Advanced Science, 11(24), 2309370.
20. Gantenbein, S., Colucci, E., Käch, J., Trachsel, E., Coulter, F. B., Rühs, P. A., ... & Studart, A. R. (2023). Three-dimensional printing of mycelium hydrogels into living complex materials. Nature Materials, 22(1), 128-134.
21. Islam, M. R., Tudryn, G., Bucinell, R., Schadler, L., & Picu, R. C. (2017). Morphology and mechanics of fungal mycelium. Scientific reports, 7(1), 13070.
22. Kang, X., Kirui, A., Muszyński, A., Widanage, M. C. D., Chen, A., Azadi, P., ... & Wang, T. (2018). Molecular architecture of fungal cell walls revealed by solid-state NMR. Nature communications, 9(1), 2747.
23. Phillips, N., Weerasekera, R., Roberts, N., Gandia, A., & Adamatzky, A. (2024). Electrical signal transfer characteristics of mycelium-bound composites and fungal fruiting bodies. Fungal Ecology, 71, 101358.
24. Fukasawa, Y., Akai, D., Takehi, T., & Osada, Y. (2024). Electrical integrity and week-long oscillation in fungal mycelia. Scientific Reports, 14(1), 15601.
25. Fischer, M. W., & Money, N. P. (2010). Why mushrooms form gills: efficiency of the lamellate morphology. Fungal Biology, 114(1), 57-63.
26. Pylkkänen, R., Werner, D., Bishoyi, A., Weil, D., Scoppola, E., Wagermaier, W., ... & Mohammadi, P. (2023). The complex structure of Fomes fomentarius represents an architectural design for high-performance ultralightweight materials. Science advances, 9(8), eade5417.

27. Gibson, L. J., & Ashby, M. F. (1997). Cellular solids: Structure and properties (2nd ed.). Cambridge University Press.
28. Zhang, Q., Barri, K., Yu, H., Wan, Z., Lu, W., Luo, J., & Alavi, A. H. (2023). Bio-Inspired Morphological Evolution of Metastructures with New Operation Modalities. Advanced Intelligent Systems, 5(5), 2300019.
29. ISO 13314, Mechanical testing of metals: Ductility testing: Compression test for porous and cellular metals. International Organization for Standardization, 2011.
30. Wang, Z. L. (2013). Triboelectric nanogenerators as new energy technology for self-powered systems and as active mechanical and chemical sensors. ACS Nano, 7(11), 9533–9557.
31. Diaz, A. F., & Felix-Navarro, R. M. (2004). A semi-quantitative tribo-electric series for polymeric materials: the influence of chemical structure and properties. Journal of Electrostatics, 62(4), 277-290.
32. Zhang, J., & Ma, S. (2025). A triboelectric nanogenerator based on TPU/PLA for basketball motion monitoring. ChemistryOpen, 14(2), e202400241.
33. Wang, Z. L. (2017). On Maxwell's displacement current for energy and sensors: the origin of nanogenerators. Materials today, 20(2), 74-82.
34. Wang, Z. L. (2020). On the first principle theory of nanogenerators from Maxwell's equations. Nano Energy, 68, 104272.
35. Luo, J., Lu, W., Jiao, P., Jang, D., Barri, K., Wang, J., ... & Alavi, A. H. (2025). Wireless electronic-free mechanical metamaterial implants. Materials Today, 83, 145-156.
36. ISO 7743. Rubber, vulcanized or thermoplastic—Determination of compression stress-strain properties. International Organization for Standardization, 2017.
37. Niu, S., Wang, S., Lin, L., Liu, Y., Zhou, Y. S., Hu, Y., & Wang, Z. L. (2013). Theoretical study of contact-mode triboelectric nanogenerators as an effective power source. Energy & Environmental Science, 6(12), 3576-3583.
38. Liu, D., Zhou, L., Cui, S., Gao, Y., Li, S., Zhao, Z., ... & Wang, Z. L. (2022). Standardized measurement of dielectric materials’ intrinsic triboelectric charge density through the suppression of air breakdown. Nature Communications, 13(1), 6019.

# Supplementary Materials

## Living Mechanical Metamaterials Access an Inverse-Ashby Regime, Self-heal, and Power Wireless Sensing

**Wenxuan Meng[1], Wenyun Lu[1], Jianzhe Luo[1], Kaveh Barri[2], Yeheng Min[3], Pengcheng Jiao[3], Amir H. Alavi[1,4,a]**

[1] *Department of Civil and Environmental Engineering, University of Pittsburgh, Pittsburgh, PA, USA*
[2] *Department of Civil and Systems Engineering, Johns Hopkins University, Baltimore, MD, USA*
[3] *State Key Laboratory of Ocean Sensing & Ocean College, Zhejiang University, Zhoushan, China*
[4] *Department of Mechanical Engineering and Materials Science, University of Pittsburgh, Pittsburgh, PA, USA*
[a] Email: alavi@pitt.edu (A.H. Alavi)

## Supplementary Note 1. Mechanical characterization of the fungal-composite phase and uncolonized architectures

All specimens were maintained in a humidity-controlled Mushroom Eco Box growth chamber throughout incubation (Fig. S1a). Specimens were removed only for scheduled imaging and testing and returned to the chamber immediately afterward (Fig. S1b). To characterize the mechanical evolution of the fungal-composite phase independently of the architected lattice geometry, specimens measuring 20 mm × 20 mm × 20 mm were grown individually in 1-mm-thick TPU boxes fabricated from the same TPU used for the MycoMM frameworks (Fig. S1c). The specimens were prepared using the same fungal material and maintained under the same incubation, hydration, and nutrient-delivery conditions as the MycoMM specimens. For compression testing, the fungal specimens were carefully demolded from their TPU bounding boxes to ensure a pure, unconfined stress state and to eliminate measurement artifacts caused by lateral confinement or wall friction. Unconfined uniaxial compression tests were then conducted directly on the bare fungal cubes on Days 1, 5, 10, 20, and 30 using the same loading and modulus-extraction procedures applied to the full MycoMM lattices. The effective compressive modulus, $E$, increased from 0.463 MPa on Day 1 to 0.497, 0.533, 0.546, and 0.585 MPa on Days 5, 10, 20, and 30, respectively (Figs. S1d–h). These independently measured values were used as the time-dependent fungal-composite properties in the theoretical mechanical model. The printed architectures were mechanically characterized before fungal integration to establish their baseline responses. Representative uncolonized MycoMM-α, MycoMM-β, and MycoMM-γ specimens and their nominal stress–strain responses are shown in Fig. S1i–n. The corresponding effective moduli were 1.548, 0.619, and 0.754 MPa, respectively. Uncolonized controls were maintained for 30 days under the same incubation and hydration conditions as the living specimens and then retested. Their $E$ remained within 0.5% of the initial values, indicating negligible time-dependent evolution of the printed frameworks in the absence of the fungal phase.

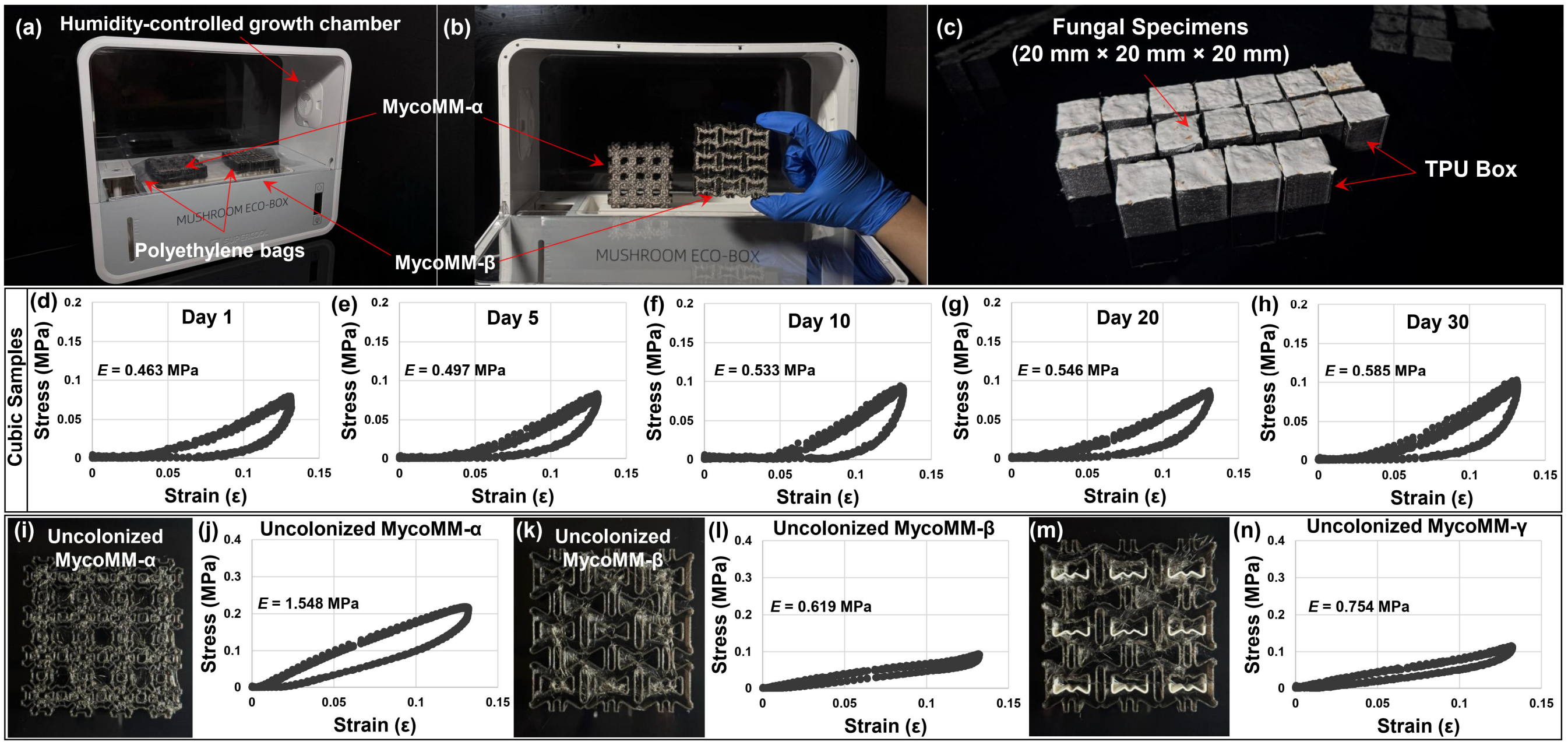

**Fig. S1 | Constituent and baseline mechanical characterization. (a)(b)** Representative incubation of MycoMM-α and MycoMM-β specimens in the humidity-controlled growth chamber. **(c)** Cubic fungal-composite specimens (20 mm × 20 mm × 20 mm) prepared in TPU boxes. **(d-h)** Representative nominal stress–strain responses measured on Days 1, 5, 10, 20, and 30, respectively, with $E$ of 0.463, 0.497, 0.533, 0.546, and 0.585 MPa. **(i,j)** Uncolonized MycoMM-α specimen and corresponding nominal stress–strain response. **(k,l)** Uncolonized MycoMM-β specimen and corresponding response. **(m,n)** Uncolonized MycoMM-γ specimen and corresponding response.

## Supplementary Note 2. Growth-dependent mechanical response and analytical idealization

The time-dependent physical and mechanical properties of the three MycoMM architectures are summarized in Tables S1–S3. Their force–displacement responses were measured throughout the 30-day colonization period. The structural stiffness, $k$, of MycoMM-α increased from 60.65 N $mm^{-1}$ on Day 1 to 66.81 N $mm^{-1}$ on Day 30 (Figs. S2a–e), while that of MycoMM-β increased from 20.27 to 23.75 N $mm^{-1}$ over the same period (Figs. S2f–j). The representative Model I and Model II structural idealizations used in the reduced-order analytical model of MycoMM-β are shown in Fig. S2k. The growth progression and corresponding force–displacement responses of MycoMM-γ are shown in Figs. S3f–k; its structural stiffness increased from 26.87 N $mm^{-1}$ on Day 1 to 29.29 N $mm^{-1}$ on Day 30.

**Table S1 | Time-dependent physical and mechanical properties of MycoMM-α.**

| Day | Weight (g) | Volume ($cm^3$) | $\rho$ ($g/cm^3$) | E (MPa) | $\rho/\rho_0$ | $\Delta\rho/\rho_0$ (%) | $E/E_0$ | $\Delta E/E_0$ (%) |
| --- | --- | --- | --- | --- | --- | --- | --- | --- |
| 1 | 35.01 | 93.51 | 0.374 | 1.669 | 1.000 | 0.0% | 1.000 | 0.00 |
| 5 | 33.98 | 93.51 | 0.363 | 1.745 | 0.971 | -2.9% | 1.045 | 4.52 |
| 10 | 32.87 | 93.51 | 0.352 | 1.767 | 0.939 | -6.1% | 1.059 | 5.86 |
| 20 | 30.91 | 93.51 | 0.331 | 1.785 | 0.883 | -11.7% | 1.070 | 6.96 |
| 30 | 30.32 | 93.51 | 0.324 | 1.798 | 0.866 | -13.4% | 1.077 | 7.73 |

**Table S2 | Time-dependent physical and mechanical properties of MycoMM-β.**

| Day | Weight (g) | Volume ($cm^3$) | $\rho$ ($g/cm^3$) | E (MPa) | $\rho/\rho_0$ | $\Delta\rho/\rho_0$ (%) | $E/E_0$ | $\Delta E/E_0$ (%) |
| --- | --- | --- | --- | --- | --- | --- | --- | --- |
| 1 | 31.340 | 93.51 | 0.335 | 0.712 | 1 | 0.0% | 1.000 | 0.00 |
| 5 | 30.340 | 93.51 | 0.324 | 0.740 | 0.968 | -3.2% | 1.039 | 3.90 |
| 10 | 29.130 | 93.51 | 0.312 | 0.763 | 0.929 | -7.1% | 1.071 | 7.09 |
| 20 | 26.930 | 93.51 | 0.288 | 0.770 | 0.859 | -14.1% | 1.081 | 8.15 |
| 30 | 26.230 | 93.51 | 0.281 | 0.821 | 0.837 | -16.3% | 1.153 | 15.32 |

**Table S3 | Time-dependent physical and mechanical properties of MycoMM-γ.**

| Day | Weight (g) | Volume ($cm^3$) | $\rho$ ($g/cm^3$) | E (MPa) | $\rho/\rho_0$ | $\Delta\rho/\rho_0$ (%) | $E/E_0$ | $\Delta E/E_0$ (%) |
| --- | --- | --- | --- | --- | --- | --- | --- | --- |
| 1 | 31.43 | 93.51 | 0.336 | 0.864 | 1 | 0.0% | 1.000 | 0.00 |
| 5 | 31.19 | 93.51 | 0.334 | 0.892 | 0.992 | -0.8% | 1.033 | 3.25 |
| 10 | 30.25 | 93.51 | 0.323 | 0.934 | 0.962 | -3.8% | 1.081 | 8.06 |
| 20 | 28.79 | 93.51 | 0.308 | 0.982 | 0.916 | -8.4% | 1.136 | 13.63 |
| 30 | 27.92 | 93.51 | 0.299 | 1.037 | 0.888 | -11.2% | 1.200 | 20.03 |

## Supplementary Note 3. Mechanical controls, self-healing, and dormancy

### Heat-killed MycoMM-α control

A heat-killed MycoMM-α specimen was used to distinguish biologically driven mechanical evolution from changes associated with hydration, passive material redistribution, compaction, or aging of the printed framework (Fig. S2l). Its $E$ increased only from 1.686 MPa on Day 1 to 1.704 MPa on Day 30, corresponding to a change of approximately 1.1% (Figs. S2m,n). Over the same period, its mass decreased from 34.94 to 34.73 g and its effective density decreased from 0.374 to 0.371 g $cm^{-3}$, representing changes of approximately 0.6% and 0.8%, respectively. The limited mechanical and physical evolution of the heat-killed control indicates that passive moisture redistribution, handling, and incubation alone were insufficient to reproduce the more pronounced adaptive response of the living MycoMM-α specimens.

### Healing after localized material removal

Localized damage was introduced by removing material from selected regions of the MycoMM-β lattice. The intact specimen exhibited an $E$ of 1.225 MPa on Day 60, which decreased to 0.955 MPa immediately after damage (Fig. S3a,b). Following a 15-day recovery period, the self-healed specimen reached 1.148 MPa on Day 75 (Fig. S3c), demonstrating substantial restoration of the mechanical response through fungal regrowth across the damaged region.

### Healing after ligament cracking

A second damage mode was introduced to the MycoMM-β lattice by creating an approximately 1 mm × 1.6 mm crack in a mechanically active ligament. The damaged specimen exhibited an $E$ of 0.816 MPa on Day 75 (Fig. S3d). After a further healing period, the modulus increased to 0.988 MPa on Day 90, accompanied by visible partial reconnection of the damaged region (Fig. S3e). This experiment demonstrates that the living phase can contribute to partial mechanical recovery following a localized crack, although the extent of recovery depends on damage geometry and the continuity of the remaining growth pathway.

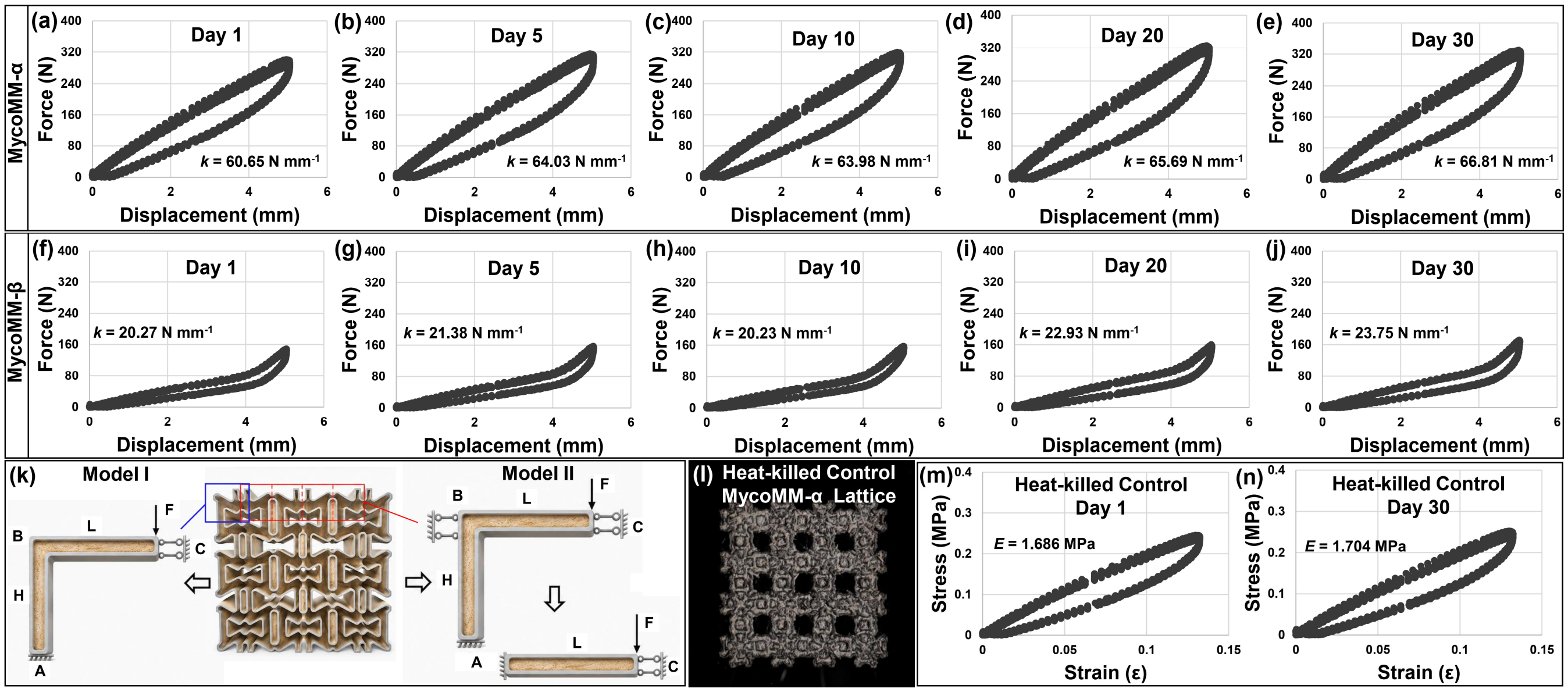

**Fig. S2 | Growth-dependent structural response, analytical idealization, and heat-killed mechanical control.** **(a–e)** Force–displacement responses of MycoMM-α on Days 1, 5, 10, 20, and 30, with structural stiffness values of 60.65, 64.03, 63.98, 65.69, and 66.81 N $mm^{-1}$, respectively. **(f–j)** Force–displacement responses of MycoMM-β on Days 1, 5, 10, 20, and 30, with structural stiffness values of 20.27, 21.38, 20.23, 22.93, and 23.75 N $mm^{-1}$, respectively. **(k)** Representative Model I and Model II structural idealizations used in the reduced-order analytical model of MycoMM-β. **(l)** Heat-killed MycoMM-α control. **(m,n)** Nominal stress–strain responses of the heat-killed MycoMM-α control on Days 1 and 30, showing effective compressive moduli of 1.686 and 1.704 MPa, respectively.

### Dormancy control

The dormant MycoMM-β specimen was used to assess whether mechanical evolution paused under conditions that suppressed fungal activity and resumed after reactivation.

## Supplementary Note 4. Electromechanical control experiments

### Silicone–caron nano tube control TENG

A nonliving control TENG was fabricated using the same MycoMM-γ architecture, with a silicone matrix containing 1 wt% carbon nanotubes replacing the fungal electrode phase (Fig. S3l). The integrated TPU–PLA contact regions and conductive silicone–carbon nanotube phase produced a strong periodic voltage response with peak amplitudes approaching 6,000 mV under 0.5 Hz mechanical loading (Fig. S3m). This control verifies that the architecture, triboelectric material pairing, and electrical collection configuration can generate a clear deformation-synchronized signal independently of fungal activity.

### Representative contact–separation deformation

Representative undeformed and compressed states of MycoMM-γ at nominal strains of 0 and 6.6%, respectively, are shown in Fig. S3n. The transparent PMMA front plate allows direct visualization of lattice deformation during loading.

### Heat-killed MycoMM-γ damage-sensing control

Following the self-powered damage-sensing study, the same loading and signal-acquisition procedure was applied to a heat-killed MycoMM-γ control. The recorded trace contained only low-amplitude background fluctuations without a discernible deformation-synchronized voltage response (Fig. S3o). This result supports the role of the viable fungal phase as the biologically integrated electrode and signal-collection pathway in the living MycoMM-γ system.

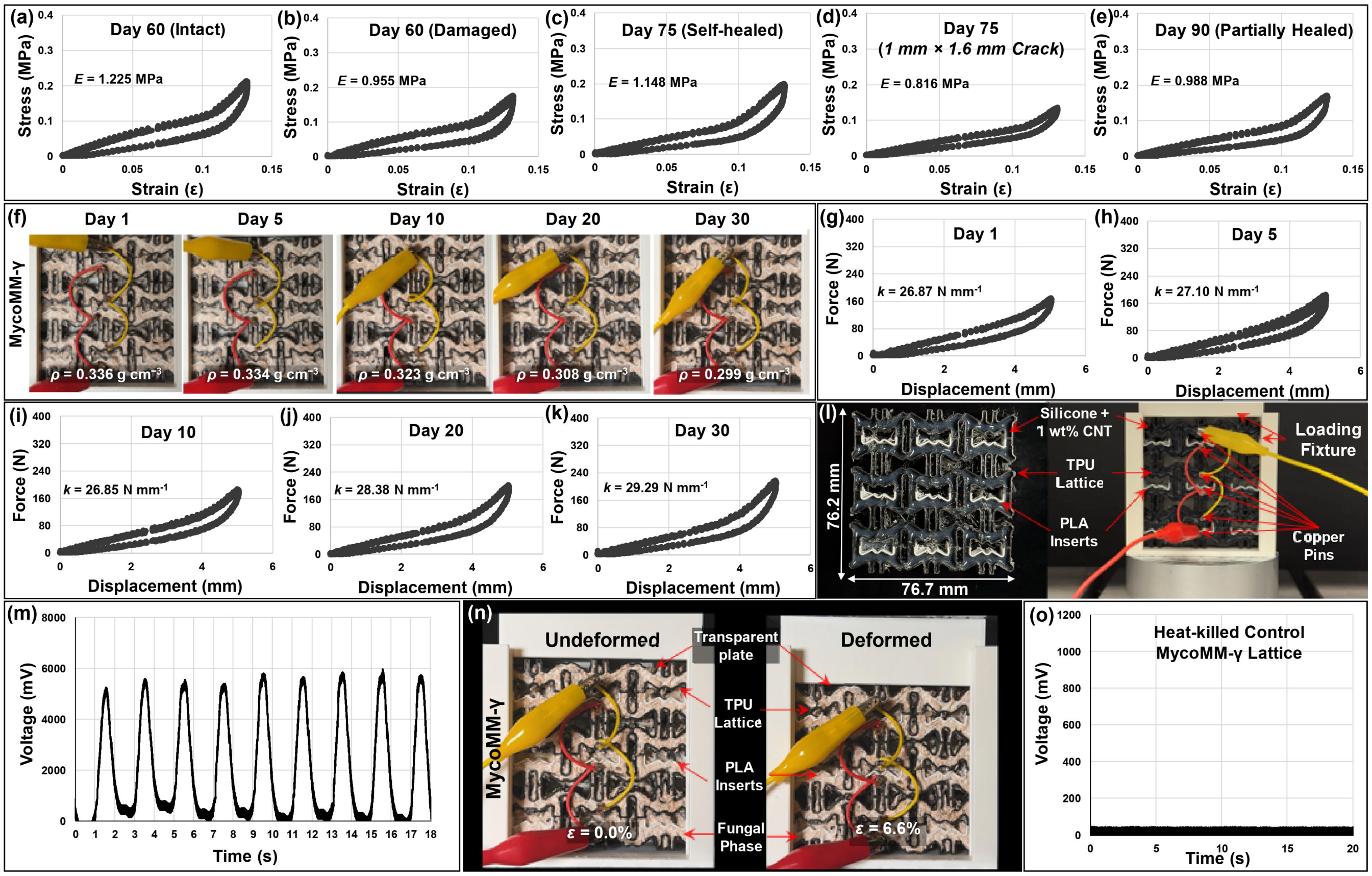

**Fig. S3 | Self-healing, growth-dependent mechanics, and electromechanical controls. (a,b)** Nominal stress–strain responses of an intact MycoMM-β specimen and the same specimen immediately after localized material removal on Day 60, with effective compressive moduli of 1.225 and 0.955 MPa, respectively. **(c)** Response of MycoMM-β after 15 days of self-healing on Day 75, with an $E$ of 1.148 MPa. **(d)** Response after introducing an approximately 1 mm × 1.6 mm ligament crack on Day 75, with an $E$ of 0.816 MPa. **(e)** Response after partial healing on Day 90, with an $E$ of 0.988 MPa. **(f)** Growth progression of MycoMM-γ from Day 1 to Day 30, with effective densities of 0.336, 0.334, 0.323, 0.308, and 0.299 g $cm^{-3}$. **(g-k)** Force–displacement responses of MycoMM-γ on Days 1, 5, 10, 20, and 30, with structural stiffness values of 26.87, 27.10, 26.85, 28.38, and 29.29 N $mm^{-1}$, respectively. **(l)** Nonliving control TENG containing a silicone matrix with 1 wt% carbon nanotubes in place of the fungal electrode phase and the corresponding loading configuration. **(m)** Periodic voltage generated by the silicone–carbon nanotube control under 0.5 Hz loading. **(n)** Representative undeformed and compressed states of MycoMM-γ at nominal strains of 0 and 6.6%, respectively, within the transparent PMMA fixture. **(o)** Voltage response of the heat-killed MycoMM-γ control during the final self-powered damage-sensing test, showing only low-amplitude background fluctuations.

**Video S1. Representative uniaxial compression testing of MycoMM-α.**
**Video S2. Representative uniaxial compression testing of MycoMM-β.**
**Video S3. Deformation of MycoMM-γ and representative wired and remotely detected wireless signals at Day 30.**